\documentclass[11pt]{article}
\usepackage[T1]{fontenc}
\usepackage[utf8]{inputenc}
\usepackage{lmodern}
\usepackage[a4paper,margin=18mm]{geometry}
\usepackage{amsmath,amssymb,amsthm}
\usepackage{microtype,enumitem}
\usepackage{tikz}
\usepackage{authblk}
\usetikzlibrary{arrows.meta,shapes.geometric,decorations.pathreplacing,calc}
\usepackage[numbers,sort&compress]{natbib}
\usepackage{aliascnt}
\usepackage[colorlinks=true,linkcolor=blue!70!black,citecolor=green!45!black,urlcolor=magenta!70!black]{hyperref}
\newcommand{\doi}[1]{\href{https://doi.org/#1}{\nolinkurl{doi:#1}}}
\setlist{itemsep=0.3em,topsep=0.5em}
\allowdisplaybreaks[2]
\newtheorem{theorem}{Theorem}
\newaliascnt{lemma}{theorem}
\newtheorem{lemma}[lemma]{Lemma}
\aliascntresetthe{lemma}
\newaliascnt{proposition}{theorem}
\newtheorem{proposition}[proposition]{Proposition}
\aliascntresetthe{proposition}
\newaliascnt{corollary}{theorem}
\newtheorem{corollary}[corollary]{Corollary}
\aliascntresetthe{corollary}

\theoremstyle{definition}
\newcounter{paperdefinition}
\newtheorem{definition}[paperdefinition]{Definition}
\theoremstyle{plain}
\newaliascnt{definition}{paperdefinition} 

\newcommand{\frameMainResult}[1]{%
  \par\medskip\noindent
  \begin{tikzpicture}
    \node[draw=black,line width=\fboxrule,inner xsep=9pt,inner ysep=6pt] {%
      \begin{minipage}{\dimexpr\linewidth-20pt\relax}
        #1
      \end{minipage}%
    };
  \end{tikzpicture}%
  \par\medskip
}

\newcommand{\NS}{\mathsf{NS}}
\newcommand{\NSb}{\mathsf{NS}_2}
\newcommand{\Svet}{\mathsf{S}_2}
\newcommand{\HS}{\mathcal H}
\newcommand{\C}{\mathbb C}
\newcommand{\id}{\mathbb I}
\newcommand{\ket}[1]{\lvert#1\rangle}
\newcommand{\bra}[1]{\langle#1\rvert}
\newcommand{\norm}[1]{\lVert #1\rVert}
\newcommand{\Span}{\operatorname{span}}

\newcommand{\oxfordmath}{\small Mathematical Institute, University of Oxford, Woodstock Road, Oxford OX2 6GG, UK}

\makeatletter
\renewcommand{\section}{\@startsection{section}{1}{\z@}%
  {-13pt plus -2pt minus -1pt}{6pt plus 1pt}{\normalfont\Large\bfseries}}
\renewcommand{\subsection}{\@startsection{subsection}{2}{\z@}%
  {-11pt plus -2pt minus -1pt}{5pt plus 1pt}{\normalfont\large\bfseries}}
\makeatother
\AtBeginDocument{%
  \fontsize{10.95pt}{13.4pt}\selectfont%
  \setlength{\abovedisplayskip}{6.5pt plus 2pt minus 2pt}%
  \setlength{\belowdisplayskip}{6.5pt plus 2pt minus 2pt}%
  \setlength{\belowdisplayshortskip}{5pt plus 2pt minus 1pt}%
}
\title{Equivalence of genuine multipartite entanglement and nonlocality for pure states}
\author[1]{Xiang Li}
\author[2,1]{Oscar Scholin}
\author[1]{Yukun Zhang\thanks{Corresponding author: \href{mailto:yukun.zhang@maths.ox.ac.uk}{\texttt{yukun.zhang@maths.ox.ac.uk}}.}}
\affil[1]{\oxfordmath}
\affil[2]{\small Department of Atomic and Laser Physics, University of Oxford, Oxford OX1 3PU, UK}

\date{\today}
\hypersetup{pdftitle={Equivalence of genuine multipartite entanglement and nonlocality for pure states}}

\makeatletter
\renewcommand{\@maketitle}{%
  \begingroup\centering
  {\LARGE\bfseries\@title\par}%
  \ifx\@author\@empty\else\medskip{\large\@author\par}\fi
  \ifx\@date\@empty\else\smallskip\@date\par\fi
  \endgroup}
\makeatother
\begin{document}
\maketitle
\begin{abstract}
Quantum entanglement can produce correlations between distant particles that defy any local explanation based on their shared past and individual measurement choices.
For a system of many particles that are entangled as a whole, can we always find measurements to reveal nonlocality involving every particle?
For every genuinely multipartite entangled pure state in finite dimensions, we construct a test using local measurements on a single copy. 
This proves the equivalence between genuine multipartite entanglement (GME) and genuine multipartite nonlocality (GMNL).
If two groups of observers are linked only by a shared hidden variable, at least one group must allow signaling among its members to reproduce the test results from a GME pure state. 
This holds even if the grouping of observers on each trial depends on the hidden variable.
For four or more parties, we find GME pure states that admit a model in which two fixed groups can reproduce the statistics of arbitrary local measurements using such signaling.
Yet suitable measurements on these same states force any such model to rely on signaling in nearly every trial. Our results reveal the fundamental role of the nonsignaling principle in the relationship between GME and GMNL.
\end{abstract}

{\hypersetup{linkcolor=red!50!black}
\setcounter{tocdepth}{2}
\tableofcontents}

\section{Introduction}\label{sec:introduction}
Quantum mechanics gives us a probabilistic description of a physical system even when we know its wavefunction exactly.
Could a more complete description in terms of hidden variables account for these probabilities while preserving locality?
This question lies at the heart of the debate initiated by Einstein, Podolsky and Rosen~\cite{Einstein1935,Schrodinger1935}. The answer to this question can be found in the correlations between measurements performed on distant particles.
When two observers measure an entangled pair, neither can change the other's outcome probabilities by choosing a different measurement~\cite{PR1994,Brunner2014}. 
Yet Bell showed that their joint statistics can violate an inequality obeyed by every local hidden-variable model~\cite{Bell1964,CHSH1969,Hensen2015}.
By Gisin's theorem, suitable local measurements yield such a violation for every entangled pure state of the pair~\cite{Gisin1991,GisinPeres1992}.

The same conclusion holds for any number of particles, each measured by a different observer~\cite{PopescuRohrlich1992,Gachechiladze2017,Yu2012}.
A Bell violation, however, may involve just two of the observers.
Suppose now that the particles are in a pure state that is entangled across every division into two groups, a property known as genuine multipartite entanglement~\cite{Horodecki2009,GuhneToth2009}.
Can a Bell experiment with one copy of the state per trial always reveal nonlocality involving all the observers (i.e. genuine multipartite nonlocality)?

Svetlichny~\cite{Svetlichny1987} proposed testing whether two groups of observers could reproduce the correlations using only shared randomness between the groups.
The shared random variable may specify a different grouping on each trial~\cite{Collins2002,Seevinck2002,Bancal2009}.
In Svetlichny's original model, each observer's answer may depend on the measurement settings of everyone in the group. 

The $\NSb$-local model~\cite{Bancal2013,Gallego2012} allows nonlocality within each of the two groups but rules out signaling.
The observers in a group may share correlations stronger than quantum mechanics permits~\cite{PR1994}.
Yet even if they all knew the value of the shared variable, no observer could send a message to the others by choosing what to measure. 
Under this nonsignaling requirement, the answer is known to be affirmative for three qubits~\cite{YuOh2013,Stachura2024} and for several families of multiqubit pure states~\cite{Chen2014,Wojcik2026,Makuta2025}.
For an arbitrary genuinely entangled $n$-party pure state, Contreras-Tejada, Palazuelos and de Vicente~\cite{Contreras2021} showed how to rule out all $\NSb$-local models using $n-1$ copies.
They used a separate copy to entangle one observer with each of the others and asked whether a single copy would suffice.

We prove that one copy suffices for any number of parties in arbitrary finite local dimensions.
For each genuinely entangled pure state, we choose the measurements so that every division into groups constrains the probability of the same joint outcome.
We can then combine these constraints into a single Bell inequality valid for all $\NSb$-local models.
The state violates this inequality with finitely many local rank-one projective measurements.

On the other hand, Bancal et~al.~\cite{Bancal2013} showed that a Bell experiment can exclude all $\NSb$-local models yet admit a Svetlichny model.
We show that this distinction can persist even when the observers are free to change their measurements.
For every $n\ge4$, we find a genuinely entangled $n$-party pure state for which every finite Bell experiment admits a Svetlichny model across a fixed bipartition.
Suppose we try to reproduce the data by mixing an $\NSb$-local model with arbitrary nonsignaling correlations.
By varying only their measurements on this state, the observers can force the weight of the $\NSb$-local model in any such mixture arbitrarily close to zero.
We also show that a Haar-random pure state of many qubits typically admits a Svetlichny model across each bipartition separating one qubit from the rest.

\section{Genuine multipartite nonlocality of pure states}\label{sec:result}

In this section, we introduce two notions of multipartite locality and state our main results.

Consider $n\ge2$ parties sharing a pure state $\ket\psi\in\HS_V$, where $V=\{1,\ldots,n\}$ denotes the set of parties.
For any $S\subseteq V$, we write $\HS_S=\bigotimes_{i\in S}\C^{d_i}$ with $2\le d_i<\infty$.
A \emph{cut} $S\mid\bar S$ is a partition of $V$ into two nonempty subsets $S$ and $\bar S=V\setminus S$.

\begin{definition}[Genuine multipartite entanglement]\label{def:gme}
A pure state $\ket\psi$ \emph{factors} across a cut $S\mid\bar S$ if $\ket\psi=\ket{\phi}_S\otimes\ket{\chi}_{\bar S}$.
It is \emph{genuinely multipartite entangled} (GME) if it factors across no cut~\cite{GuhneToth2009,Contreras2021}.
\end{definition}

In each trial of a Bell experiment, the parties share one copy of $\ket\psi$.
Each party $i$ chooses a \emph{setting} $x_i$ and records an \emph{outcome} $a_i$ without communicating with the others~\cite{Bell1964,Brunner2014}.
All setting and outcome sets are finite.
Each setting $x_i$ specifies a positive operator-valued measure (POVM) on $\C^{d_i}$ whose effects $M_i^{(a_i | x_i)}\ge0$ are labeled by the outcomes $a_i$ and satisfy $\sum_{a_i}M_i^{(a_i | x_i)}=\id_{d_i}$~\cite{Watrous2018,Barrett2002}.

We write $\mathbf x=(x_1,\ldots,x_n)$ for the chosen settings and $\mathbf a=(a_1,\ldots,a_n)$ for the recorded outcomes.
An \emph{event} $e=(\mathbf a_S | \mathbf x_S)$ specifies a setting and an outcome for each party in a subset $S\subseteq V$.
It is \emph{complete} if $S=V$.
For a complete event, the Born rule gives
\begin{equation*}
 p_\psi(\mathbf a | \mathbf x)
 =\bra\psi\bigotimes_{i\in V}M_i^{(a_i | x_i)}\ket\psi .
\end{equation*}
The correlations $p_\psi$ are nonsignaling, i.e., for any $S\subseteq V$, the settings chosen in $\bar S$ have no effect on the outcome statistics in $S$.

We are interested in whether two groups of parties can reproduce $p_\psi$ using only shared randomness between them.
In both models below, a shared random variable $\lambda$ selects a cut on each trial.
Given $\lambda$, the two groups respond independently.

The distinction lies in the correlations allowed within each group.
In a Svetlichny model, a party's outcome can depend on the settings of the other members of the group, even if this dependence disappears upon averaging over $\lambda$.
In an $\NSb$-local model, each group must satisfy the nonsignaling condition for every $\lambda$.

\begin{definition}[Nonsignaling correlations and multipartite locality]\label{def:models}
Let $p(\mathbf a | \mathbf x)$ be a correlation on $V$.
\begin{enumerate}[label=\textup{(\roman*)},ref=\thedefinition(\roman*),leftmargin=*,itemsep=2pt,topsep=3pt]
\item\label{def:ns} $p$ is \emph{nonsignaling}, written $p\in\NS(V)$, if for every $S\subseteq V$ the marginal $\sum_{\mathbf a_{\bar S}}p(\mathbf a | \mathbf x)$ depends on the settings only through $\mathbf x_S$~\cite{PR1994,Scarani2019}.
We write $p(e)=p(\mathbf a_S | \mathbf x_S)$ for this marginal probability.
\item\label{def:svet} $p\in\Svet(V)$ if $p$ admits a \emph{Svetlichny model}~\cite{Svetlichny1987,Collins2002,Seevinck2002,Bancal2009,Bancal2013} of the form
\begin{equation}\label{eq:smodel}
 p(\mathbf a | \mathbf x)=\sum_\lambda q_\lambda
 P_\lambda(\mathbf a_S | \mathbf x_S)
 Q_\lambda(\mathbf a_{\bar S} | \mathbf x_{\bar S}),
 \qquad q_\lambda\ge0,\qquad \sum_\lambda q_\lambda=1 .
\end{equation}
Here the shared random variable $\lambda$ is independent of the settings and selects a cut $S\mid\bar S$ with $S=S(\lambda)$.
The group responses $P_\lambda$ and $Q_\lambda$ are arbitrary conditional distributions.
\item\label{def:ns2} $p$ is \emph{$\NSb$-local}, written $p\in\NSb(V)$, if it admits a decomposition as in Eq.~\eqref{eq:smodel} with $P_\lambda\in\NS(S)$ and $Q_\lambda\in\NS(\bar S)$ for every $\lambda$~\cite{Bancal2013,Gallego2012}.
\end{enumerate}
\end{definition}

For two parties, both notions of locality coincide with Bell locality.
In general, $\NSb(V)\subseteq\NS(V)\cap\Svet(V)$.
We use $\NSb$-locality to define genuine multipartite nonlocality.

\begin{definition}[Genuine multipartite nonlocality]\label{def:gmnl}
A correlation $p\in\NS(V)$ exhibits \emph{genuine multipartite nonlocality} (GMNL) if $p\notin\NSb(V)$~\cite{Curchod2019,Contreras2021}.
A state can exhibit GMNL if some finite family of local measurements on one copy produces such a correlation.
\end{definition}

We can now state our first main result.

\frameMainResult{%
\begin{theorem}\label{th:main}
A pure state in finite local dimensions can exhibit GMNL on one copy if and only if it is GME.
Finitely many local rank-one projective measurements suffice.
\end{theorem}%
}

\noindent
For a given GME pure state, the \emph{same} family of measurements rules out all $\NSb$-local models, including mixtures over different cuts.

It is natural to ask whether Theorem~\ref{th:main} still holds if we replace $\NSb(V)$ by $\Svet(V)$ in Definition~\ref{def:gmnl}.
To quantify the difference between the two models, we use the notion of local content introduced by Elitzur, Popescu and Rohrlich~\cite{Elitzur1992,Branciard2010,Portmann2012} and its multipartite extensions~\cite{Almeida2010,Contreras2021,Makuta2025}.
The idea is that even if a model cannot reproduce the full distribution, it may still account for a fraction of the trials.
For $p\in\NS(V)$ and $\mathcal M\in\{\NSb(V),\Svet(V)\}$, we define the \emph{weight} of $\mathcal M$ in $p$ to be
\begin{equation}\label{eq:weight}
 w_{\mathcal M}(p)=
 \max\{t\in[0,1]:p=tq+(1-t)r,\ q\in\mathcal M,\ r\in\NS(V)\}.
\end{equation}
Here the parties use $q$ with probability $t$ and an arbitrary nonsignaling correlation $r$ with probability $1-t$, independently of the settings.
For $t>0$, $q$ is itself nonsignaling, even though a Svetlichny model for $q$ may allow signaling within each group.
The maximum is attained for finite sets of settings and outcomes~\cite{Brunner2014,Bancal2013}.
We write $w_{\NSb}$ and $w_{\Svet}$ for the two weights, suppressing $V$.

In this notation, Theorem~\ref{th:main} implies that for every GME pure state there exist local projective measurements for which $w_{\NSb}(p_\psi)<1$.
The infimum of this weight over local projective measurements need not vanish.
For instance, a two-qubit pure state with squared Schmidt coefficients $\lambda_1>\lambda_2>0$ admits a local component of weight $\lambda_1-\lambda_2$ for all local projective measurements~\cite{Portmann2012}.

Our second result shows that this infimum can vanish even for a pure state that admits a Svetlichny model for every choice of local measurements.

\frameMainResult{%
\begin{theorem}\label{th:separation}
For each $n\ge4$ there exist a finite dimension $q$ and a GME pure state on $\C^2\otimes(\C^q)^{\otimes(n-1)}$ with both of the following properties.
\begin{enumerate}[label=\textup{(\roman*)},leftmargin=*,itemsep=2pt,topsep=3pt]
\item For every finite family of local POVMs, the correlations admit a Svetlichny model across the cut separating the qubit from the other parties.
\item On this same state, finitely many local rank-one projective measurements can make the $\NSb$ weight arbitrarily small.
\end{enumerate}
\end{theorem}%
}

\noindent
More explicitly, let $p_\psi^{\mathcal B}$ denote the correlations obtained from the state in Theorem~\ref{th:separation} with a finite family $\mathcal B$ of local bases.
Keeping the state fixed and varying only $\mathcal B$, we have
\begin{equation}\label{eq:weight-separation}
 \inf_{\mathcal B} w_{\Svet}(p_\psi^{\mathcal B})=1,\qquad
 \inf_{\mathcal B} w_{\NSb}(p_\psi^{\mathcal B})=0 .
\end{equation}
Note that the Svetlichny model can use the same cut for all choices of measurements, even though the definition of $\Svet(V)$ allows the cut to vary from trial to trial.

\section{Proof of Theorem~\ref{th:main}}\label{sec:induction}

In this section, we prove Theorem~\ref{th:main} by induction on the number of parties.

Let us first note why GME is necessary.
If $\ket\psi$ factors across a cut, the Born rule gives a product of two nonsignaling correlations across that cut.
A single term in Eq.~\eqref{eq:smodel} then suffices to reproduce the data for any choice of local measurements.

\subsection{Strategy and induction hypothesis}\label{sec:strategy1}

For the converse, we seek a Bell inequality that holds for every mixture of cuts.
As in Hardy's argument~\cite{Hardy1993,Chen2014,Curchod2019}, we bound the probability of one complete event $E$ by a sum of probabilities of other events.
If we use the \emph{same} $E$ for every cut, we can add the nonnegative sums for the different cuts to obtain a bound valid for all mixtures.
The question is whether the sum can be kept small compared with $p_\psi(E)$.

More precisely, for every GME pure state and every $0<\varepsilon<1$, we will find finite families of local bases, a complete event $E$ and a sum $C(P)=\sum_{e\ne E}c_eP(e)$ over complete events, with nonnegative integer coefficients, such that
\begin{equation}\label{eq:main}
 P(E)\le C(P)\quad(P\in\NSb(V)),\qquad
 C(p_\psi)<\varepsilon p_\psi(E).
\end{equation}
For GMNL it suffices to have $C(p_\psi)<p_\psi(E)$.
The freedom to choose $\varepsilon$ will be useful when we pass from $n-1$ to $n$ parties.

Our starting point is to fix an outcome $h$ at one site $i$ and consider a Bell inequality on the remaining sites $U=V\setminus\{i\}$.
We wish to \emph{lift} this inequality to $V$ by adjoining $h$ to each event.
We need to understand for which cuts the resulting inequality is valid and how the lifting affects the quantum violation.

\medskip
\noindent\textbf{Validity across all cuts.}
Let $P$ be a product of nonsignaling responses across a cut of $V$.
For $P(h)>0$, denote the conditional distribution on $U$ by $Q(e)=P(h,e)/P(h)$.
If the cut splits $U$, conditioning on $h$ preserves the product structure across the induced cut.
Thus $Q\in\NSb(U)$, and the Bell inequality on $U$ applies.

The remaining cut is $i\mid U$.
In this case all parties in $U$ belong to the same group, so $Q$ can be any nonsignaling correlation on $U$.
This motivates the second inequality in the following definition, where we allow one additional event $g$.

\begin{definition}[Test]\label{def:test}
A test $(E,C,g)$ on $U$ consists of finitely many local orthonormal bases, a complete event $E$, a sum $C$ of event probabilities with nonnegative integer coefficients, and an event $g$ on a proper subset of $U$, such that
\begin{equation}\label{eq:smaller}
 Q(E)\le C(Q)\quad(Q\in\NSb(U)),\qquad
 Q(E)\le C(Q)+Q(g)\quad(Q\in\NS(U)).
\end{equation}
On one site only the second bound is required.
\end{definition}

\noindent\textbf{The cost of lifting.}
On the cut $i\mid U$ with $P(h)>0$, the second inequality in Eq.~\eqref{eq:smaller} gives $P(h,E)\le P(h)C(Q)+P(h,g)$.
Here $P(h)C(Q)$ is precisely the sum obtained by adjoining $h$ to each event in $C$.
If $P(h)=0$, all these joint probabilities vanish.
The difficulty is that the quantum probability of $(h,g)$ can exceed that of $(h,E)$.
We therefore seek a bound on $P(h,g)$ that holds on this cut and has a small quantum value.

To describe the bound, we use unnormalized conditional vectors.
For an event $g$ in local bases, let $\bra g$ be the product of the corresponding bras.
We write $\ket{R_g}$ for the vector obtained by applying $\bra g$ to $\ket R$ and $\ell_g(x,y)$ for the squared norm of the projection of $\ket{x_g}$ onto $\ket{y_g}$.
Explicitly,
\begin{equation}\label{eq:overlap}
 \ket{R_g}=(\bra g\otimes\id)\ket R,\qquad
 \ell_g(x,y)=\frac{|\langle y_g\vert x_g\rangle|^2}{\norm{\ket{y_g}}^2}
 \quad(\ket{y_g}\ne0).
\end{equation}
We use the Born rule without normalizing $\ket{R_g}$, so that $p_R(g,e)=p_{R_g}(e)$ for events on disjoint sites.
The empty event $\varnothing$ specifies no sites, so $\ket{R_\varnothing}=\ket R$.

Let $\ket x=\ket{\psi_h}$ and let $\ket y$ be a unit Schmidt vector on $U$ corresponding to a largest Schmidt coefficient across $i\mid U$.
In Appendix~\ref{app:lift} we compare $h$ with the outcome at $i$ that prepares $\ket y$ up to normalization.
Using additional local bases, we bound $P(h,g)$ on this cut by a sum of probabilities whose quantum value is at most $\ell_g(x,y)$ up to an arbitrarily small error.
It therefore suffices to make $C(p_x)+\ell_g(x,y)$ small compared with $p_x(E)$.

\medskip
\noindent\textbf{Choosing the conditional state.}
By varying the measurement at $i$, we can prepare any direction in the Schmidt support on $U$.
A natural choice is to take $g=\varnothing$ and prepare a vector $\ket\chi$ orthogonal to $\ket y$, so that $\ell_g(\chi,y)=0$.
The difficulty is that $\ket\chi$ may factor.
For instance, for $(\ket{000}+\ket{111})/\sqrt2$ and $\ket y=\ket{00}$, the only such direction is $\ket{11}$.

This suggests choosing the test and the conditional state together.
We allow the latter to vary along $\ket\chi+z\ket y$ and exclude common tensor factors of $\ket\chi$ and $\ket y$, since any such factor persists for every $z$.
This leads to the following induction hypothesis.
We use strong induction because a reduction may remove several sites at once.

\par\medskip
\noindent
\begin{tikzpicture}
\node[draw=black,line width=\fboxrule,inner xsep=9pt,inner ysep=6pt] {%
  \begin{minipage}{\dimexpr\linewidth-20pt\relax}
  \textbf{Statement $\mathbb{S}(n)$.}
  For every $1\le k\le n$ and every $0<\varepsilon<1$, the following hold.

  \smallskip
  \textbf{(i)} For every GME pure state $\ket\psi$ on $V$ with $|V|=k\ge2$, there exist finite families of local bases, a complete event $E$ and a sum $C$ as in Eq.~\eqref{eq:main} such that
  \begin{equation}\label{eq:induction-gme}
   P(E)\le C(P)\quad(P\in\NSb(V)),\qquad
   C(p_\psi)<\varepsilon p_\psi(E).
  \end{equation}

  \smallskip
  \textbf{(ii)} Let $\ket\chi$ and $\ket Y$ be nonzero orthogonal vectors on $k$ sites that share no tensor factor on any nonempty proper subset of the sites.
  Then there exist $z\in\C$ and a test $(E,C,g)$ with $\ket{Y_g}\ne0$ such that
  \begin{equation}\label{eq:line}
   \ket X=\ket\chi+z\ket Y,\qquad
   C(p_X)+\ell_g(X,Y)<\varepsilon p_X(E).
  \end{equation}
  \end{minipage}%
};
\end{tikzpicture}
\par\medskip
\noindent
Part~(i) gives the desired Bell inequality.
Part~(ii) gives the additional control over the overlap that we need to lift a test from $n-1$ to $n$ sites.

\subsection{The base case \texorpdfstring{$\mathbb{S}(1)$}{S(1)}}\label{sec:base}

For a single site we only need to establish part~(ii).
Choose a basis containing $\ket\chi/\norm{\ket\chi}$ and let $E$ denote the corresponding outcome.
We take $z=0$, $C=0$ and $g=\varnothing$.
The only inequality required of the test is $Q(E)\le Q(\varnothing)=1$.
Since $\ket{Y_g}=\ket Y\ne0$ and $\langle Y\vert\chi\rangle=0$, we have
\begin{equation}\label{eq:induction-base}
 C(p_\chi)+\ell_\varnothing(\chi,Y)=0
 <\varepsilon\norm{\ket\chi}^2=\varepsilon p_\chi(E).
\end{equation}
This proves $\mathbb{S}(1)$.

\subsection{The induction step \texorpdfstring{$\mathbb{S}(n-1)\Rightarrow\mathbb{S}(n)$}{S(n-1) implies S(n)}}\label{sec:induct}

Assume $\mathbb{S}(n-1)$ and fix $0<\varepsilon<1$.
We first lift the test in part~(ii) on $n-1$ sites to establish part~(i) on $n$ sites.
We then prove part~(ii) on $n$ sites, using part~(i) at the \emph{same} value of $n$ when $\ket\chi$ is GME.
The diagram summarizes the cases, with $\ket{Y_\perp}$ defined in Eq.~\eqref{eq:allblocks} below.

\par\medskip
\noindent\makebox[\linewidth][c]
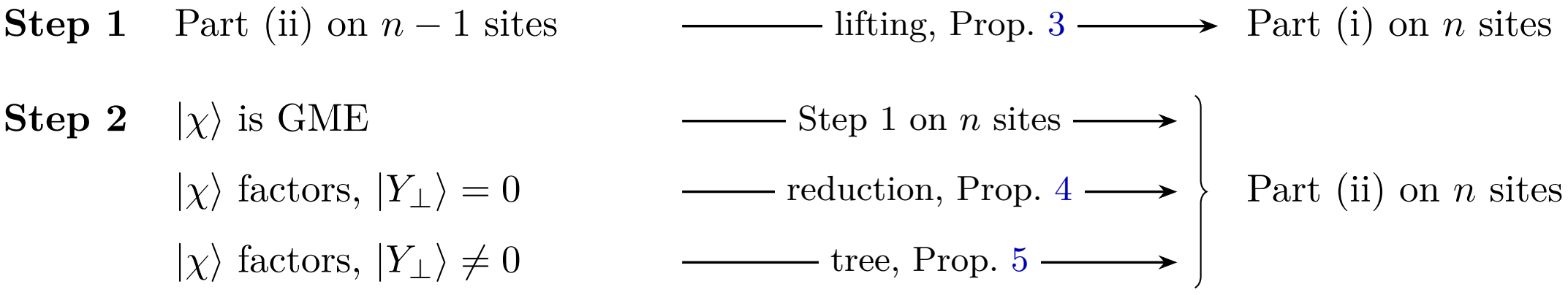
{%
\begin{tikzpicture}[
  font=\small,
  entry/.style={anchor=west,inner sep=0pt},
  arrow/.style={-{Stealth[length=1.7mm]},line width=.65pt,black},
  reason/.style={font=\footnotesize,inner xsep=3pt,inner ysep=1pt,fill=white},
  tag/.style={font=\small\bfseries,text=black,anchor=west,inner sep=0pt}]
\node[tag] at (0,0) {Step 1};
\node[entry] at (1.55,0) {Part (ii) on $n-1$ sites};
\draw[arrow] (6.15,0) -- node[reason] {lifting, Prop.~\ref{prop:lift}} (11.0,0);
\node[entry] at (11.25,0) {Part (i) on $n$ sites};
\node[tag] at (0,-.86) {Step 2};
\node[entry] at (1.55,-.86) {$\ket\chi$ is GME};
\node[entry] at (1.55,-1.50) {$\ket\chi$ factors, $\ket{Y_\perp}=0$};
\node[entry] at (1.55,-2.14) {$\ket\chi$ factors, $\ket{Y_\perp}\ne0$};
\draw[arrow] (6.15,-.86) -- node[reason] {Step~1 on $n$ sites} (10.63,-.86);
\draw[arrow] (6.15,-1.50) -- node[reason] {reduction, Prop.~\ref{prop:reduce}} (10.63,-1.50);
\draw[arrow] (6.15,-2.14) -- node[reason] {tree, Prop.~\ref{prop:tree}} (10.63,-2.14);
\draw[decorate,decoration={brace,amplitude=3pt},black] (10.79,-.63)--(10.79,-2.37);
\node[entry] at (11.25,-1.50) {Part (ii) on $n$ sites};
\end{tikzpicture}}
\par\medskip
\noindent\textbf{Step 1. The Bell inequality on $n$ sites.}
We use the following lifting bound, proved in Appendix~\ref{app:lift}.

\begin{proposition}[Lifting a conditional test]\label{prop:lift}
Let $\ket R$ be a vector on $\{i\}\cup U$.
Let $h$ at $i$ prepare $\ket x=\ket{R_h}\ne0$, and let $\ket y$ be a leading Schmidt vector on $U$ across $i\mid U$.
If $(E,C,g)$ is a test on $U$ with $\ket{y_g}\ne0$, then for every $\delta>0$ we can add finitely many local bases to obtain a test $((h,E),C',(h,g))$ on all sites with
\begin{equation}\label{eq:lift}
 C'(p_R)\le C(p_x)+\ell_g(x,y)+\delta .
\end{equation}
\end{proposition}

Let $\ket\psi$ be GME on $V$, with $|V|=n$.
Fix $i\in V$, set $U=V\setminus\{i\}$ and write the Schmidt decomposition across $i\mid U$ as
\begin{equation}\label{eq:induction-schmidt}
 \ket\psi=\sum_{j=1}^r\sqrt{\lambda_j}\ket j_i\ket{v_j}_U,\qquad
 \lambda_1\ge\cdots\ge\lambda_r>0,\qquad
 \ket y=\ket{v_1},\qquad W=\Span\{\ket{v_1},\ldots,\ket{v_r}\}.
\end{equation}
To apply part~(ii) of $\mathbb{S}(n-1)$, we need a nonzero $\ket\xi\in W\cap y^\perp$ that shares no tensor factor with $\ket y$.
If we find such a vector, part~(ii) supplies a test and a suitable superposition of $\ket\xi$ and $\ket y$ in $W$.
The existence of $\ket\xi$ follows from the GME assumption.

Indeed, $W\cap y^\perp$ is nonzero since $r\ge2$.
For each nonempty proper $A\subset U$ on which $\ket y$ has a factor $\ket{y_A}$, let $F_A=\C\ket{y_A}\otimes\HS_{U\setminus A}$.
If $W\cap y^\perp\subseteq F_A$, then $W\subseteq F_A$ since $\ket y\in F_A$.
By Eq.~\eqref{eq:induction-schmidt}, $\ket{y_A}$ would then be a factor of $\ket\psi$, contradicting GME.
Thus each $F_A$ intersects $W\cap y^\perp$ in a proper subspace.
A finite union of proper subspaces cannot cover $W\cap y^\perp$, so we may choose a nonzero $\ket\xi$ outside every $F_A$.

Applying part~(ii) to $\ket\xi,\ket y$ with $\varepsilon/2$ gives a test $(E,C,g)$ and a vector $\ket X=\ket\xi+z\ket y=\sum_j x_j\ket{v_j}$.
In particular, $\ket{y_g}\ne0$, as required by Proposition~\ref{prop:lift}.
Since $\ket X\in W$, we can prepare a multiple of $\ket X$ by measuring site $i$.
More explicitly, choose a basis at $i$ in which one outcome $h$ corresponds to the normalized bra
\begin{equation}\label{eq:prepare}
 \bra h=\left(\sum_j |x_j|^2/\lambda_j\right)^{-1/2}
         \sum_j\frac{x_j}{\sqrt{\lambda_j}}\bra j .
\end{equation}
Contracting Eq.~\eqref{eq:induction-schmidt} with $\bra h$ gives a nonzero multiple $\ket x=\ket{\psi_h}$ of $\ket X$.
Since both sides of Eq.~\eqref{eq:line} scale quadratically in $\ket X$, we have $C(p_x)+\ell_g(x,y)<\varepsilon p_x(E)/2$.
In particular, $p_x(E)>0$.
We can therefore choose $0<\delta<\varepsilon p_x(E)/2$ in Proposition~\ref{prop:lift} to obtain
\begin{equation}\label{eq:induction-lifted}
 C'(p_\psi)\le C(p_x)+\ell_g(x,y)+\delta
 <\varepsilon p_x(E)=\varepsilon p_\psi(h,E).
\end{equation}
The lifted test gives $P(h,E)\le C'(P)$ for $P\in\NSb(V)$.
We expand each marginal in $C'$ by fixing the unused settings and summing over their outcomes.
If $(h,E)$ appeared, its coefficient would be at least one, contradicting Eq.~\eqref{eq:induction-lifted} since $\varepsilon<1$.
Thus $(h,E)$ and the expanded sum satisfy both inequalities in Eq.~\eqref{eq:main}, proving part~(i).

\medskip
\noindent\textbf{Step 2. The test for a pair of vectors on $n$ sites.}
Let $\ket\chi$ and $\ket Y$ satisfy the hypotheses of part~(ii).
We first consider the case in which $\ket\chi$ is GME.
Applying Step~1 to $\ket\chi/\norm{\ket\chi}$ gives the desired test with $z=0$ and $g=\varnothing$.
Indeed, the second inequality in Eq.~\eqref{eq:smaller} then follows from $Q(E)\le1$, and $\ell_\varnothing(\chi,Y)=0$ by orthogonality.

Suppose now that $\ket\chi$ factors.
We may normalize $\ket\chi$, since rescaling $\ket\chi$ and $z$ by the same nonzero scalar preserves Eq.~\eqref{eq:line}.
Write $\ket\chi=\bigotimes_{\alpha=1}^m\ket{\chi_\alpha}$ over its finest blocks $B_1,\ldots,B_m$, with $m\ge2$ and unit factors.
Each factor $\ket{\chi_\alpha}$ is therefore either a single-site vector or GME on $B_\alpha$.
On each block we resolve the identity into the projection onto $\ket{\chi_\alpha}$ and its orthogonal complement.
The component of $\ket Y$ in the tensor product of these orthogonal complements is
\begin{equation}\label{eq:allblocks}
 \ket{Y_\perp}=
 \left(\bigotimes_{\alpha=1}^m
  (\id_{B_\alpha}-\ket{\chi_\alpha}\bra{\chi_\alpha})\right)\ket Y .
\end{equation}

\emph{Case 1.} $\ket{Y_\perp}=0$.
Each nonzero term in the expansion of $\ket Y$ retains at least one factor of $\ket\chi$, although the factor may vary from term to term.
In this case we can reduce the problem to fewer sites.

\begin{proposition}[Reduction to fewer sites]\label{prop:reduce}
If $\ket{Y_\perp}=0$, there exist nonzero orthogonal vectors $\ket\eta,\ket v$ on a nonempty proper subset of the $n$ sites that share no tensor factor.
For every $0<\varepsilon<1$, it suffices to prove part~(ii) for $\ket\eta,\ket v$ with $\varepsilon/(2n)$ to obtain part~(ii) for $\ket\chi,\ket Y$ with $\varepsilon$.
\end{proposition}

In Appendix~\ref{app:reduce} we choose measurements on the discarded blocks so that all reference directions needed for lifting approach a common limit.
A single test on the remaining sites then controls all the overlap terms.
We obtain this test by applying part~(ii) of $\mathbb{S}(n-1)$ to $\ket\eta,\ket v$ with $\varepsilon/(2n)$.
Proposition~\ref{prop:reduce} gives Eq.~\eqref{eq:line}.

\emph{Case 2.} $\ket{Y_\perp}\ne0$.
Here we construct the test directly on $n$ sites using the nonzero component in Eq.~\eqref{eq:allblocks}.
The idea is to assign a bound on the probability of a common event $E$ to each edge of a spanning tree.
For a given edge, the bound need only hold for cuts separating its endpoints.

\begin{proposition}[A common event on a spanning tree]\label{prop:tree}
If $\ket{Y_\perp}\ne0$, then for every $0<\varepsilon<1$ there exist finite local bases, a spanning tree $T$ on the sites, a complete event $E$, an event $g$ on a proper subset with $\ket{Y_g}\ne0$, and $\ket X=\ket\chi+z\ket Y$ for some $z\in\C$.
There are sums of probabilities $C_0$ and $C_e$ for $e\in T$, with nonnegative integer coefficients, such that
\begin{equation}\label{eq:induction-tree}
 \begin{aligned}
  P(E)&\le C_0(P)+P(g) &&\text{for all nonsignaling }P,\\
  P(E)&\le C_e(P) &&\text{for every product of nonsignaling responses}\\
      &&&\text{across a cut separating the endpoints of }e,
 \end{aligned}
\end{equation}
and $C_0(p_X)+\sum_{e\in T}C_e(p_X)+\ell_g(X,Y)<\varepsilon p_X(E)$.
\end{proposition}

We defer the construction to Appendix~\ref{app:tree} and explain here how it gives the desired test.
Set $C=C_0+\sum_{e\in T}C_e$.
Since $T$ is connected, every cut separates the endpoints of some edge $e$.
For each product $P$ of nonsignaling responses across this cut we have $P(E)\le C_e(P)\le C(P)$.
Averaging gives the first inequality in Eq.~\eqref{eq:smaller}, even though $e$ may vary from term to term.
The bound involving $C_0$ gives the second inequality, and the quantum estimate is precisely Eq.~\eqref{eq:line}.
This completes Step~2.

\begin{proof}[Conclusion of the proof of Theorem~\ref{th:main}]
Steps~1 and~2 establish both parts of $\mathbb{S}(n)$ for $k=n$, and the induction hypothesis covers all $k<n$.
Together with the base case, this proves $\mathbb{S}(n)$ for all $n\ge1$.
For any GME pure state on $n\ge2$ sites, part~(i) gives $p_\psi(E)>C(p_\psi)$ for a finite family of local rank-one projective measurements on one copy.
By Eq.~\eqref{eq:main}, these correlations lie outside $\NSb(V)$.
\end{proof}

We conclude with two observations about Eq.~\eqref{eq:main}.
The first concerns the distinction between the weight of a local component in the full distribution and its contribution to a particular event.
Consider a decomposition of $p_\psi$ as in Eq.~\eqref{eq:weight} with $q\in\NSb(V)$.
Since all coefficients in $C$ are nonnegative, $tq(E)\le tC(q)\le C(p_\psi)<\varepsilon p_\psi(E)$.
Thus the $\NSb$-local component accounts for less than an $\varepsilon$ fraction of the occurrences of $E$, even if its weight in the full distribution is substantial.

The second observation is that we can arrange for every complete event to have positive probability.
The amplitude of each event is a nonzero multilinear form in the local bras, so its zero set has empty interior in the space of local bases.
There are only finitely many complete events.
A sufficiently small generic perturbation of the bases therefore avoids all these zero sets while preserving the strict inequality in Eq.~\eqref{eq:main}.

\section{Proof of Theorem~\ref{th:separation}}\label{sec:sv}

In this section, we prove Theorem~\ref{th:separation} and derive a related result for Haar-random multiqubit states.

\subsection{Strategy}\label{sec:sv-strategy}

Let $m=n-1\ge3$ and denote the parties by $A_1,\ldots,A_m$ and Bob, who holds a qubit $B$.
We establish the two parts of Theorem~\ref{th:separation} in reverse order.

For part~(ii), we construct a family of states $\ket{\Psi_Z}$ parametrized by a unit vector $\ket Z$.
For any $j$, we can prepare a Bell pair between $A_j$ and Bob by conditioning on the outcomes of the other parties.
Testing all $m$ pairs bounds the $\NSb$ weight for \emph{every} $\ket Z$, since each cut separates Bob from some $A_j$.

For part~(i), we need \emph{one} $\ket Z$ for which all local measurements admit a Svetlichny model across $A_1\cdots A_m\mid B$.
We obtain such a model by choosing $\ket Z$ so that every product of local rank-one POVMs prepares a nearly uniform ensemble on Bob's qubit.

\subsection{Testing every cut}\label{sec:star}\label{sec:balance}

Each $A_j$ holds a register with index $i_j\in[d]=\{1,\ldots,d\}$ and an additional qubit.
For a unit vector $\ket Z=\sum_{\mathbf i\in[d]^m}\ket{\mathbf i}\ket{z_{\mathbf i}}$ in $(\C^d)^{\otimes m}\otimes\C^2$, define
\begin{equation}\label{eq:partners}
 \ket{\Psi_Z}=\frac1{\sqrt2}\sum_{\mathbf i\in[d]^m}\ket{\mathbf i}
 \left(\ket0^{\otimes m}\ket{z_{\mathbf i}}+
       \ket1^{\otimes m}\ket{Jz_{\mathbf i}}\right),
 \qquad J\begin{pmatrix}z_0\\z_1\end{pmatrix}
 =\begin{pmatrix}-\bar z_1\\\bar z_0\end{pmatrix}.
\end{equation}
The spin flip $J$ preserves norms and sends each qubit vector to an orthogonal one~\cite{Wootters1998}.
To localize a Bell pair~\cite{Localizable2004,Popp2005} between $A_j$ and Bob, each $A_k$ with $k\ne j$ measures its index in the computational basis and its qubit in the basis $(\ket0\pm\ket1)/\sqrt2$.
The signs affect only the relative phase in Eq.~\eqref{eq:partners}, while the qubit at $A_j$ keeps the two terms orthogonal.
Consequently Bob's conditional state is maximally mixed whenever the outcome has positive probability.

The pairs $(A_j,B)$ form a star centered at Bob~\cite{Contreras2021,Batle2026}.
On each edge we use a chained Bell test~\cite{BraunsteinCaves1990,Barrett2006,Aolita2012} with $2M$ binary settings alternating between $A_j$ and Bob.
We count a loss if consecutive outcomes differ or the endpoints agree.
Any deterministic assignment that agrees at every consecutive pair must also agree at the endpoints.
Thus every assignment incurs at least one loss, and the sum of the $2M$ loss probabilities is at least one for local models.

\begin{lemma}[Conditional Bell pairs, Appendix~\ref{app:localize}]\label{lem:localize}
For any $j$, measuring all other $A_k$ in fixed local bases leaves $A_j$ and Bob maximally entangled with Schmidt rank two for every outcome string $h$ of positive probability.
For each integer $M\ge2$, one can fix rank-one projective settings for all $(j,h)$ in advance so that, conditional on $h$, each comparison loses with probability $\sin^2(\pi/(4M))$.
\end{lemma}

Since we include the settings for every $(j,h)$, neither $A_j$ nor Bob needs to know $h$ when choosing a setting.
We group the rank-one outcomes into two classes when evaluating the chain.
For a correlation $P$, let $I_j(P)$ be the sum of the joint probabilities $P(h,\text{loss})$ over all strings $h$ and all $2M$ comparisons in the corresponding chain.
We include even strings of zero quantum probability.
Let $p_M$ denote the quantum correlations of this experiment.

\begin{proposition}\label{prop:star}
For every $\ket Z$, the correlations $p_M$ of this experiment satisfy
\begin{equation}\label{eq:star}
 w_{\NSb}(p_M)\le\sum_{j=1}^m I_j(p_M)
 =2mM\sin^2\!\left(\frac{\pi}{4M}\right)\xrightarrow[M\to\infty]{}0 .
\end{equation}
\end{proposition}

\begin{proof}
Consider a product $P$ of nonsignaling responses across a cut and choose $A_j$ on the opposite side from Bob.
Nonsignaling within each group ensures that $P(h)$ is independent of the settings of $A_j$ and Bob.
For $P(h)>0$, conditioning on $h$ leaves a product of the two parties' responses.
The local bound on the chain for $(j,h)$ therefore gives a contribution of at least $P(h)$ to $I_j(P)$.
Summing over the strings $h$ gives $I_j(P)\ge\sum_h P(h)=1$.

Although $j$ may depend on the cut, nonnegativity gives $\sum_j I_j(P)\ge1$ for every cut and hence for every mixture~\cite{Almeida2010,Makuta2025}.
Thus $p=tq+(1-t)r$ in Eq.~\eqref{eq:weight} with $q\in\NSb(V)$ implies $\sum_j I_j(p)\ge t$.

By Lemma~\ref{lem:localize}, each chain contributes $p_M(h)\,2M\sin^2(\pi/(4M))$.
Summing over $h$ and $j$ gives Eq.~\eqref{eq:star}.
\end{proof}
Equation~\eqref{eq:star} takes the $\NSb$ weight to zero only in the limit $M\to\infty$. 
Every finite experiment can be chosen to have strictly positive weight~\cite{Barrett2006,Renner2026}. 
Indeed, we can first make the sum of losses smaller than any prescribed positive tolerance and then perturb the bases slightly. The sum stays below the tolerance, and we can
make every complete event have positive probability. 
In this finite experiment,  we can subtract a small multiple of the uniform product distribution and normalize the remainder to obtain a nonsignaling distribution. Thus the $\NSb$ weight of the perturbed correlations is strictly positive.

\subsection{A Svetlichny model across the qubit cut}\label{sec:uniform}\label{sec:ensemble}

We now choose $\ket Z$ so that $\ket{\Psi_Z}$ satisfies part~(i) of Theorem~\ref{th:separation}.
Grouping $A_1,\ldots,A_m$ into a single party, Alice, reduces the problem to Bell locality for Alice and Bob.
Alice's measurements are products of local measurements.
Her response in the model can depend on the entire tuple $x$ of local settings.
In particular, at fixed $\lambda$ the probability of $h$ can depend on the setting of $A_j$, so the argument in Proposition~\ref{prop:star} no longer applies.
It suffices to consider rank-one POVMs, since we can refine each local measurement and subsequently group the outcomes.

For a given $x$, each outcome $a$ of positive probability $p_a^x$ prepares a pure state with Bloch vector $\mathbf u_a^x$ on Bob's qubit.
The resulting ensemble defines a probability measure $\mu_x=\sum_a p_a^x\delta_{\mathbf u_a^x}$ on the Bloch sphere.
All the $\mu_x$ have the same mean, namely the Bloch vector of Bob's reduced state~\cite{Schrodinger1935,HJW1993}.
Writing Bob's effects as $\nu^y(b)(\id_2-\mathbf v_b^y\cdot\boldsymbol\sigma)$ with $\|\mathbf v_b^y\|=1$, we obtain from the Born rule and completeness~\cite{Watrous2018}
\begin{equation}\label{eq:sphere}
 p(a,b | x,y)=p_a^x\nu^y(b)(1-\mathbf u_a^x\cdot\mathbf v_b^y),\qquad
 \sum_b\nu^y(b)=1,\qquad\sum_b\nu^y(b)\mathbf v_b^y=0 .
\end{equation}
The following criterion for Bell locality is expressed entirely in terms of the measures $\mu_x$.

\begin{lemma}[Locality, Appendix~\ref{app:local}]\label{lem:sphere}
There is a weak neighborhood $\mathcal N$ of the uniform measure $\omega$ on $\mathbb S^2$ such that Eq.~\eqref{eq:sphere} is Bell local for every finite experiment whenever the $\mu_x$ lie in $\mathcal N$ and have a common mean.
\end{lemma}

Our goal is therefore to find a single state for which $\mu_x\in\mathcal N$ for every product measurement $x$.
Choose $\ket Z$ according to Haar measure~\cite{Sommers2001,Hayden2006}.
Since $JU=UJ$ for $U\in\mathrm{SU}(2)$, rotating Bob's qubit preserves the distribution of $\ket{\Psi_Z}$.
Thus $\mathbb E_Z\mu_x=\omega$ for each fixed $x$.
The essential point is to obtain concentration around this mean uniformly over all product measurements, since the parties can choose their settings with knowledge of the state.
The following lemma extends the analysis for a fixed measurement basis~\cite{Goldstein2016,Cotler2023} to this setting.

\begin{lemma}[Uniformity, Appendix~\ref{app:concentration}]\label{lem:uniform}
Consider $\ket{\Psi_Z}$ with Haar-random $\ket Z$ at fixed $m\ge3$ as $d\to\infty$, or a Haar-random state of $m+1$ qubits as $m\to\infty$.
Let $D$ be Alice's joint dimension.
For any weak neighborhood of $\omega$, with probability at least $1-e^{-cD}$ every product of local rank-one POVMs yields a measure in that neighborhood.
This holds for sufficiently large $D$, with $c>0$ depending only on the neighborhood and, in the first case, on $m$.
\end{lemma}

\begin{proposition}\label{prop:svmodel}
For all sufficiently large $d$, some $\ket{\Psi_Z}$ admits a Svetlichny model across $A_1\cdots A_m\mid B$ for every finite family of local POVMs.
\end{proposition}

\begin{proof}
Apply Lemma~\ref{lem:uniform} with $D=(2d)^m$ and the neighborhood $\mathcal N$ from Lemma~\ref{lem:sphere}.
For sufficiently large $d$, there is positive probability that every $\mu_x$ lies in $\mathcal N$.
Fix such a $\ket Z$.
Since the measures have a common mean, Lemma~\ref{lem:sphere} gives a Bell-local model for Alice and Bob for any finite family of settings.
\end{proof}

\phantomsection\label{sec:sv-proof}
\begin{proof}[Proof of Theorem~\ref{th:separation}]
The state in Proposition~\ref{prop:svmodel} satisfies part~(i) with $q=2d$.
Since Proposition~\ref{prop:star} holds for every $\ket Z$, it gives part~(ii) for the same state.
The state must be GME, since factorization across any cut would imply $w_{\NSb}(p_M)=1$ for every $M$.
\end{proof}

\subsection{Haar-random multiqubit states}\label{sec:qubits}

The second case of Lemma~\ref{lem:uniform} allows us to apply the same locality criterion when all parties hold qubits.
We can then choose any one of the qubits to play the role of Bob.

\begin{corollary}\label{cor:qubits}
For sufficiently large $n$, with probability at least $1-e^{-c2^n}$ for some absolute $c>0$, a Haar-random pure state of $n$ qubits is GME and admits a Svetlichny model across each single-qubit cut for all finite families of local POVMs.
\end{corollary}

\begin{proof}
Fix Bob's qubit, so that $D=2^{n-1}$.
As in Proposition~\ref{prop:svmodel}, Lemmas~\ref{lem:sphere} and~\ref{lem:uniform} bound the failure probability for this cut by $e^{-c'2^{n-1}}$.
A union bound over the $n$ choices of Bob's qubit gives $n e^{-c'2^{n-1}}\le e^{-c2^n}$ for sufficiently large $n$.
For any fixed cut, factorization forces all $2\times2$ minors of the coefficient matrix to vanish, a condition of Haar measure zero.
Since there are finitely many cuts, the state is GME with probability one.
\end{proof}

The Svetlichny model in Corollary~\ref{cor:qubits} may depend on the choice of the isolated qubit.
For the same GME state, Theorem~\ref{th:main} gives a single experiment that rules out all $\NSb$-local models.

\section{Discussion}\label{sec:discussion}

We have shown that every GME pure state in finite dimensions can exhibit GMNL on a single copy. This extension of Gisin's theorem relies on nonsignaling within groups. For each $n\ge4$, we find GME pure states for which every finite Bell experiment admits a Svetlichny model across the same bipartition. Yet on these states we can make the $\NSb$ weight arbitrarily small by varying only the measurements.

The local model in these examples separates Bob from the other observers, even though his qubit is maximally entangled with their combined system. If they could measure that system jointly, they could attain the quantum maximum of the CHSH expression with Bob~\cite{CHSH1969,Cirelson1980,Brunner2014}.

For two parties in arbitrary finite dimensions and for three qubits, two settings per party suffice for a strict violation~\cite{Gisin1991,GisinPeres1992,Stachura2024}. In our construction the number of settings depends on the state. It would be useful to know whether a bound depending only on the number of parties and their local dimensions suffices in Theorem~\ref{th:main}. Theorem~\ref{th:separation} leaves a different question in the three-party case. Our uniform estimate requires at least three parties in the group opposite the qubit. It remains to determine whether a genuinely entangled tripartite pure state can admit a Svetlichny model for all finite families of local POVMs.


\medskip
\noindent\textbf{Note added.}
In the final stages of preparing this manuscript, the authors became aware of a document posted on Zenodo~\cite{ZhangGisin2026} that also reports a multipartite version of Gisin's theorem in the single-copy setting.

\section*{Acknowledgments}
X.L.~is supported by the UKRI Frontier Research Grant, underwriting the ERC Advanced Grant “Generalized Symmetries in Quantum Field Theory and Quantum Gravity” (Schafer-Nameki).
O.S.~acknowledges support from the Engineering and Physical Sciences Research Council (EPSRC) and Thales UK Limited through an Industrial CASE studentship. Y.Z.~thanks UKRI for funding through the Future Leaders Fellowship project titled Theory to Enable Practical Quantum Advantage (MR/Y015843/1).

\section*{AI disclosure}
This work grew out of a broader research project of the authors on genuine multipartite entanglement, which motivated their investigation of the multipartite extension of Gisin’s theorem.
Through multiple rounds of mathematical exploration with GPT-6 Astra and GPT-6.2 Astra, the authors obtained an initial existence proof based on algebraic geometry.
They then worked extensively on simplifying the mathematical arguments with the assistance of AI, ultimately arriving at a constructive proof.
The authors further refined the construction and clarified its underlying mathematical ideas, leading to the simpler and more natural proof presented in this work.
Claude Opus 5.5 was used to assist with formal verification in Lean, proof checking, and manuscript revision, and GPT-6.3 Astra was used to further improve the presentation.
The authors have independently verified the final proofs and take full responsibility for the results and conclusions of this work.

\begingroup
\fontsize{10pt}{12pt}\selectfont
\bibliographystyle{unsrtnat}
\bibliography{ref}

@article{Brunner2014,
  author = {Brunner, Nicolas and Cavalcanti, Daniel and Pironio, Stefano and Scarani, Valerio and Wehner, Stephanie},
  title = {{Bell} nonlocality},
  journal = {Reviews of Modern Physics},
  volume = {86},
  pages = {419--478},
  year = {2014},
  doi = {10.1103/RevModPhys.86.419},
  eprint = {1303.2849},
  archivePrefix = {arXiv}
}

@incollection{Scarani2019,
  author = {Scarani, Valerio},
  title = {Formalizing {Bell} Nonlocality},
  booktitle = {{Bell} Nonlocality},
  chapter = {2},
  pages = {25--42},
  publisher = {Oxford University Press},
  year = {2019},
  doi = {10.1093/oso/9780198788416.003.0002}
}

@article{Bell1964,
  author = {Bell, John S.},
  title = {On the {Einstein Podolsky Rosen} paradox},
  journal = {Physics Physique Fizika},
  volume = {1},
  pages = {195--200},
  year = {1964},
  doi = {10.1103/PhysicsPhysiqueFizika.1.195}
}

@article{Bancal2013,
  author = {Bancal, Jean-Daniel and Barrett, Jonathan and Gisin, Nicolas and Pironio, Stefano},
  title = {Definitions of multipartite nonlocality},
  journal = {Physical Review A},
  volume = {88},
  pages = {014102},
  year = {2013},
  doi = {10.1103/PhysRevA.88.014102},
  eprint = {1112.2626},
  archivePrefix = {arXiv},
  primaryClass = {quant-ph}
}

@article{Contreras2021,
  author = {Contreras-Tejada, Patricia and Palazuelos, Carlos and de Vicente, Julio I.},
  title = {Genuine Multipartite Nonlocality Is Intrinsic to Quantum Networks},
  journal = {Physical Review Letters},
  volume = {126},
  pages = {040501},
  year = {2021},
  doi = {10.1103/PhysRevLett.126.040501},
  eprint = {2004.01722},
  archivePrefix = {arXiv},
  primaryClass = {quant-ph}
}

@book{Watrous2018,
  author = {Watrous, John},
  title = {The Theory of Quantum Information},
  publisher = {Cambridge University Press},
  year = {2018},
  doi = {10.1017/9781316848142}
}

@article{Curchod2019,
  author = {Curchod, Florian J. and Almeida, Mafalda L. and Ac{\'i}n, Antonio},
  title = {A versatile construction of {Bell} inequalities for the multipartite scenario},
  journal = {New Journal of Physics},
  volume = {21},
  pages = {023016},
  year = {2019},
  doi = {10.1088/1367-2630/aaff2d},
  eprint = {1808.10688},
  archivePrefix = {arXiv},
  primaryClass = {quant-ph}
}

@article{GuhneToth2009,
  author = {G{\"u}hne, Otfried and T{\'o}th, G{\'e}za},
  title = {Entanglement detection},
  journal = {Physics Reports},
  volume = {474},
  pages = {1--75},
  year = {2009},
  doi = {10.1016/j.physrep.2009.02.004}
}

@article{Chen2014,
  author = {Chen, Qing and Yu, Sixia and Zhang, Chengjie and Lai, C. H. and Oh, C. H.},
  title = {Test of Genuine Multipartite Nonlocality without Inequalities},
  journal = {Physical Review Letters},
  volume = {112},
  pages = {140404},
  year = {2014},
  doi = {10.1103/PhysRevLett.112.140404},
  eprint = {1305.4472},
  archivePrefix = {arXiv},
  primaryClass = {quant-ph}
}

@article{Hardy1993,
  author = {Hardy, Lucien},
  title = {Nonlocality for two particles without inequalities for almost all entangled states},
  journal = {Physical Review Letters},
  volume = {71},
  pages = {1665--1668},
  year = {1993},
  doi = {10.1103/PhysRevLett.71.1665}
}

@article{CHSH1969,
  author = {Clauser, John F. and Horne, Michael A. and Shimony, Abner and Holt, Richard A.},
  title = {Proposed Experiment to Test Local Hidden-Variable Theories},
  journal = {Physical Review Letters},
  volume = {23},
  pages = {880--884},
  year = {1969},
  doi = {10.1103/PhysRevLett.23.880}
}

@article{BraunsteinCaves1990,
  author = {Braunstein, Samuel L. and Caves, Carlton M.},
  title = {Wringing out better {Bell} inequalities},
  journal = {Annals of Physics},
  volume = {202},
  number = {1},
  pages = {22--56},
  year = {1990},
  doi = {10.1016/0003-4916(90)90339-P}
}

@article{Barrett2006,
  author = {Barrett, Jonathan and Kent, Adrian and Pironio, Stefano},
  title = {Maximally nonlocal and monogamous quantum correlations},
  journal = {Physical Review Letters},
  volume = {97},
  pages = {170409},
  year = {2006},
  doi = {10.1103/PhysRevLett.97.170409},
  eprint = {quant-ph/0605182},
  archivePrefix = {arXiv}
}

@article{Walgate2000,
  author = {Walgate, Jonathan and Short, Anthony J. and Hardy, Lucien and Vedral, Vlatko},
  title = {Local Distinguishability of Multipartite Orthogonal Quantum States},
  journal = {Physical Review Letters},
  volume = {85},
  pages = {4972--4975},
  year = {2000},
  doi = {10.1103/PhysRevLett.85.4972},
  eprint = {quant-ph/0007098},
  archivePrefix = {arXiv}
}

@article{Boschi1997,
  author = {Boschi, D. and Branca, S. and {De Martini}, F. and Hardy, L.},
  title = {Ladder Proof of Nonlocality without Inequalities: Theoretical and Experimental Results},
  journal = {Physical Review Letters},
  volume = {79},
  pages = {2755--2758},
  year = {1997},
  doi = {10.1103/PhysRevLett.79.2755}
}

@article{Portmann2012,
  author = {Portmann, Samuel and Branciard, Cyril and Gisin, Nicolas},
  title = {Local content of all pure two-qubit states},
  journal = {Physical Review A},
  volume = {86},
  pages = {012104},
  year = {2012},
  doi = {10.1103/PhysRevA.86.012104},
  eprint = {1204.2982},
  archivePrefix = {arXiv}
}

@article{HJW1993,
  author = {Hughston, Lane P. and Jozsa, Richard and Wootters, William K.},
  title = {A complete classification of quantum ensembles having a given density matrix},
  journal = {Physics Letters A},
  volume = {183},
  number = {1},
  pages = {14--18},
  year = {1993},
  doi = {10.1016/0375-9601(93)90880-9}
}

@article{ChenDjokovicFactors2015,
  author = {Chen, Lin and {\DJ}okovi{\'c}, Dragomir Z.},
  title = {Dimension formula for induced maximal faces of separable states and genuine entanglement},
  journal = {Quantum Information Processing},
  volume = {14},
  pages = {3335--3350},
  year = {2015},
  doi = {10.1007/s11128-015-1051-8},
  eprint = {1501.00745},
  archivePrefix = {arXiv}
}

@article{ChenDjokovic2015,
  author = {Chen, Lin and {\DJ}okovi{\'c}, Dragomir Z.},
  title = {Boundary of the set of separable states},
  journal = {Proceedings of the Royal Society A},
  volume = {471},
  pages = {20150102},
  year = {2015},
  doi = {10.1098/rspa.2015.0102},
  eprint = {1404.0738},
  archivePrefix = {arXiv}
}

@article{Stachura2024,
  author = {Stachura, Ignacy and Makuta, Owidiusz and Augusiak, Remigiusz},
  title = {Single {Bell} inequality to detect genuine nonlocality in three-qubit pure genuinely entangled states},
  journal = {New Journal of Physics},
  volume = {26},
  pages = {093029},
  year = {2024},
  doi = {10.1088/1367-2630/ad7753},
  eprint = {2406.14078},
  archivePrefix = {arXiv},
  primaryClass = {quant-ph}
}

@article{Wojcik2026,
  author = {W{\'o}jcik, Jakub and Bruzda, Wojciech and Stachura, Ignacy and Augusiak, Remigiusz},
  title = {Equivalence of genuine multipartite entanglement and nonlocality of nearly symmetric multiqubit pure states},
  journal = {New Journal of Physics},
  volume = {28},
  pages = {064504},
  year = {2026},
  doi = {10.1088/1367-2630/ae6e96},
  eprint = {2510.13296},
  archivePrefix = {arXiv},
  primaryClass = {quant-ph}
}

@article{Zwerger2019,
  author = {Zwerger, M. and D{\"u}r, W. and Bancal, J.-D. and Sekatski, P.},
  title = {Device-Independent Detection of Genuine Multipartite Entanglement for All Pure States},
  journal = {Physical Review Letters},
  volume = {122},
  pages = {060502},
  year = {2019},
  doi = {10.1103/PhysRevLett.122.060502},
  eprint = {1809.02381},
  archivePrefix = {arXiv},
  primaryClass = {quant-ph}
}

@article{Gisin1991,
  author = {Gisin, Nicolas},
  title = {{Bell}'s inequality holds for all non-product states},
  journal = {Physics Letters A},
  volume = {154},
  number = {5--6},
  pages = {201--202},
  year = {1991},
  doi = {10.1016/0375-9601(91)90805-I}
}

@article{GisinPeres1992,
  author = {Gisin, Nicolas and Peres, Asher},
  title = {Maximal violation of {Bell}'s inequality for arbitrarily large spin},
  journal = {Physics Letters A},
  volume = {162},
  number = {1},
  pages = {15--17},
  year = {1992},
  doi = {10.1016/0375-9601(92)90949-M}
}

@article{Davis1971,
  author = {Davis, Chandler},
  title = {The {Toeplitz--Hausdorff} theorem explained},
  journal = {Canadian Mathematical Bulletin},
  volume = {14},
  number = {2},
  pages = {245--246},
  year = {1971},
  doi = {10.4153/CMB-1971-042-7}
}

@article{Acin2015,
  author = {Ac{\'i}n, Antonio and Fritz, Tobias and Leverrier, Anthony and Sainz, Ana Bel{\'e}n},
  title = {A combinatorial approach to nonlocality and contextuality},
  journal = {Communications in Mathematical Physics},
  volume = {334},
  pages = {533--628},
  year = {2015},
  doi = {10.1007/s00220-014-2260-1},
  eprint = {1212.4084},
  archivePrefix = {arXiv}
}

@misc{YuOh2013,
  author = {Yu, Sixia and Oh, C. H.},
  title = {Tripartite entangled pure states are tripartite nonlocal},
  year = {2013},
  eprint = {1306.5330},
  archivePrefix = {arXiv},
  primaryClass = {quant-ph},
  howpublished = {\href{https://arxiv.org/abs/1306.5330}{\mbox{arXiv:1306.5330}}}
}

@article{PopescuRohrlich1992,
  author = {Popescu, Sandu and Rohrlich, Daniel},
  title = {Generic quantum nonlocality},
  journal = {Physics Letters A},
  volume = {166},
  number = {5--6},
  pages = {293--297},
  year = {1992},
  doi = {10.1016/0375-9601(92)90711-T}
}

@article{Gachechiladze2017,
  author = {Gachechiladze, Mariami and G{\"u}hne, Otfried},
  title = {Completing the proof of ``{Generic quantum nonlocality}''},
  journal = {Physics Letters A},
  volume = {381},
  number = {15},
  pages = {1281--1285},
  year = {2017},
  doi = {10.1016/j.physleta.2016.10.001},
  eprint = {1607.02948},
  archivePrefix = {arXiv},
  primaryClass = {quant-ph}
}

@article{Yu2012,
  author = {Yu, Sixia and Chen, Qing and Zhang, Chengjie and Lai, C. H. and Oh, C. H.},
  title = {All Entangled Pure States Violate a Single {Bell}'s Inequality},
  journal = {Physical Review Letters},
  volume = {109},
  pages = {120402},
  year = {2012},
  doi = {10.1103/PhysRevLett.109.120402},
  eprint = {1205.1179},
  archivePrefix = {arXiv},
  primaryClass = {quant-ph}
}

@article{Svetlichny1987,
  author = {Svetlichny, George},
  title = {Distinguishing three-body from two-body nonseparability by a {Bell}-type inequality},
  journal = {Physical Review D},
  volume = {35},
  pages = {3066--3069},
  year = {1987},
  doi = {10.1103/PhysRevD.35.3066}
}

@article{Gallego2012,
  author = {Gallego, Rodrigo and W{\"u}rflinger, Lars E. and Ac{\'i}n, Antonio and Navascu{\'e}s, Miguel},
  title = {Operational framework for nonlocality},
  journal = {Physical Review Letters},
  volume = {109},
  pages = {070401},
  year = {2012},
  doi = {10.1103/PhysRevLett.109.070401},
  eprint = {1112.2647},
  archivePrefix = {arXiv},
  primaryClass = {quant-ph}
}

@article{Makuta2025,
  author = {Makuta, Owidiusz and Augusiak, Remigiusz},
  title = {All genuinely entangled stabilizer subspaces are multipartite fully nonlocal},
  journal = {npj Quantum Information},
  volume = {11},
  pages = {144},
  year = {2025},
  doi = {10.1038/s41534-025-01080-3},
  eprint = {2312.08757},
  archivePrefix = {arXiv},
  primaryClass = {quant-ph}
}

@article{PR1994,
  author = {Popescu, Sandu and Rohrlich, Daniel},
  title = {Quantum nonlocality as an axiom},
  journal = {Foundations of Physics},
  volume = {24},
  pages = {379--385},
  year = {1994},
  doi = {10.1007/BF02058098}
}

@article{Schrodinger1935,
  author = {Schr{\"o}dinger, Erwin},
  title = {Discussion of probability relations between separated systems},
  journal = {Proceedings of the Cambridge Philosophical Society},
  volume = {31},
  pages = {555--563},
  year = {1935},
  doi = {10.1017/S0305004100013554}
}

@article{Horodecki2009,
  author = {Horodecki, Ryszard and Horodecki, Pawe{\l} and Horodecki, Micha{\l} and Horodecki, Karol},
  title = {Quantum entanglement},
  journal = {Reviews of Modern Physics},
  volume = {81},
  pages = {865--942},
  year = {2009},
  doi = {10.1103/RevModPhys.81.865}
}

@article{Hensen2015,
  author = {Hensen, B. and Bernien, H. and Dr{\'e}au, A. E. and Reiserer, A. and Kalb, N. and Blok, M. S. and Ruitenberg, J. and Vermeulen, R. F. L. and Schouten, R. N. and Abell{\'a}n, C. and Amaya, W. and Pruneri, V. and Mitchell, M. W. and Markham, M. and Twitchen, D. J. and Elkouss, D. and Wehner, S. and Taminiau, T. H. and Hanson, R.},
  title = {Loophole-free {Bell} inequality violation using electron spins separated by 1.3 kilometres},
  journal = {Nature},
  volume = {526},
  pages = {682--686},
  year = {2015},
  doi = {10.1038/nature15759}
}

@article{Collins2002,
  author = {Collins, Daniel and Gisin, Nicolas and Popescu, Sandu and Roberts, David and Scarani, Valerio},
  title = {{Bell}-type inequalities to detect true $n$-body nonseparability},
  journal = {Physical Review Letters},
  volume = {88},
  pages = {170405},
  year = {2002},
  doi = {10.1103/PhysRevLett.88.170405}
}

@article{Almeida2010,
  author = {Almeida, Mafalda L. and Cavalcanti, Daniel and Scarani, Valerio and Ac{\'i}n, Antonio},
  title = {Multipartite fully nonlocal quantum states},
  journal = {Physical Review A},
  volume = {81},
  pages = {052111},
  year = {2010},
  doi = {10.1103/PhysRevA.81.052111}
}

@article{Elitzur1992,
  author = {Elitzur, Avshalom C. and Popescu, Sandu and Rohrlich, Daniel},
  title = {Quantum nonlocality for each pair in an ensemble},
  journal = {Physics Letters A},
  volume = {162},
  pages = {25--28},
  year = {1992},
  doi = {10.1016/0375-9601(92)90952-I}
}

@book{Vershynin2018,
  author = {Vershynin, Roman},
  title = {High-Dimensional Probability: An Introduction with Applications in Data Science},
  publisher = {Cambridge University Press},
  year = {2018},
  doi = {10.1017/9781108231596}
}

@article{Tropp2012,
  author = {Tropp, Joel A.},
  title = {User-friendly tail bounds for sums of random matrices},
  journal = {Foundations of Computational Mathematics},
  volume = {12},
  pages = {389--434},
  year = {2012},
  doi = {10.1007/s10208-011-9099-z}
}

@article{Dariano2005,
  author = {D'Ariano, Giacomo Mauro and Lo Presti, Paoloplacido and Perinotti, Paolo},
  title = {Classical randomness in quantum measurements},
  journal = {Journal of Physics A: Mathematical and General},
  volume = {38},
  pages = {5979--5991},
  year = {2005},
  doi = {10.1088/0305-4470/38/26/010}
}

@article{Cotler2023,
  author = {Cotler, Jordan S. and Mark, Daniel K. and Huang, Hsin-Yuan and Hern{\'a}ndez, Felipe and Choi, Joonhee and Shaw, Adam L. and Endres, Manuel and Choi, Soonwon},
  title = {Emergent quantum state designs from individual many-body wave functions},
  journal = {PRX Quantum},
  volume = {4},
  pages = {010311},
  year = {2023},
  doi = {10.1103/PRXQuantum.4.010311}
}

@article{Fine1982,
  author = {Fine, Arthur},
  title = {Hidden variables, joint probability, and the {Bell} inequalities},
  journal = {Physical Review Letters},
  volume = {48},
  pages = {291--295},
  year = {1982},
  doi = {10.1103/PhysRevLett.48.291}
}

@article{Barrett2002,
  author = {Barrett, Jonathan},
  title = {Nonsequential positive-operator-valued measurements on entangled mixed states do not always violate a {Bell} inequality},
  journal = {Physical Review A},
  volume = {65},
  pages = {042302},
  year = {2002},
  doi = {10.1103/PhysRevA.65.042302}
}

@article{Bancal2009,
  author = {Bancal, Jean-Daniel and Branciard, Cyril and Gisin, Nicolas and Pironio, Stefano},
  title = {Quantifying multipartite nonlocality},
  journal = {Physical Review Letters},
  volume = {103},
  pages = {090503},
  year = {2009},
  doi = {10.1103/PhysRevLett.103.090503}
}

@article{Branciard2010,
  author = {Branciard, Cyril and Gisin, Nicolas and Scarani, Valerio},
  title = {Local content of bipartite qubit correlations},
  journal = {Physical Review A},
  volume = {81},
  pages = {022103},
  year = {2010},
  doi = {10.1103/PhysRevA.81.022103}
}

@article{Aolita2012,
  author = {Aolita, Leandro and Gallego, Rodrigo and Cabello, Ad{\'a}n and Ac{\'i}n, Antonio},
  title = {Fully nonlocal, monogamous, and random genuinely multipartite quantum correlations},
  journal = {Physical Review Letters},
  volume = {108},
  pages = {100401},
  year = {2012},
  doi = {10.1103/PhysRevLett.108.100401}
}

@article{Localizable2004,
  author = {Verstraete, F. and Popp, M. and Cirac, J. I.},
  title = {Entanglement versus correlations in spin systems},
  journal = {Physical Review Letters},
  volume = {92},
  pages = {027901},
  year = {2004},
  doi = {10.1103/PhysRevLett.92.027901}
}

@article{Popp2005,
  author = {Popp, M. and Verstraete, F. and Mart{\'i}n-Delgado, M. A. and Cirac, J. I.},
  title = {Localizable entanglement},
  journal = {Physical Review A},
  volume = {71},
  pages = {042306},
  year = {2005},
  doi = {10.1103/PhysRevA.71.042306}
}

@article{Goldstein2016,
  author = {Goldstein, Sheldon and Lebowitz, Joel L. and Mastrodonato, Christian and Tumulka, Roderich and Zangh{\`i}, Nino},
  title = {Universal probability distribution for the wave function of a quantum system entangled with its environment},
  journal = {Communications in Mathematical Physics},
  volume = {342},
  pages = {965--988},
  year = {2016},
  doi = {10.1007/s00220-015-2536-0}
}

@article{Hayden2006,
  author = {Hayden, Patrick and Leung, Debbie W. and Winter, Andreas},
  title = {Aspects of generic entanglement},
  journal = {Communications in Mathematical Physics},
  volume = {265},
  pages = {95--117},
  year = {2006},
  doi = {10.1007/s00220-006-1535-6}
}

@article{Sommers2001,
  author = {{\.Z}yczkowski, Karol and Sommers, Hans-J{\"u}rgen},
  title = {Induced measures in the space of mixed quantum states},
  journal = {Journal of Physics A: Mathematical and General},
  volume = {34},
  pages = {7111--7125},
  year = {2001},
  doi = {10.1088/0305-4470/34/35/335}
}

@book{Billingsley1999,
  author = {Billingsley, Patrick},
  title = {Convergence of Probability Measures},
  edition = {2nd},
  publisher = {Wiley},
  year = {1999},
  doi = {10.1002/9780470316962}
}

@misc{Renner2026,
  author = {Renner, Martin J. and Lobo, Edwin Peter and Konderak, Arturo and Augusiak, Remigiusz and Ac{\'i}n, Antonio},
  title = {All pure entangled states can lead to fully nonlocal correlations},
  eprint = {2604.26605},
  archivePrefix = {arXiv},
  howpublished = {\href{https://arxiv.org/abs/2604.26605}{\mbox{arXiv:2604.26605}}},
  year = {2026}
}

@misc{Batle2026,
  author = {Batle, Josep and Bia{\l}ecki, Tomasz and Bednorz, Adam},
  title = {Device-independent witnesses of genuine multipartite entanglement and nonlocality for {GHZ} states and {Bell}-pair tree},
  year = {2026},
  eprint = {2611.15283},
  archivePrefix = {arXiv},
  howpublished = {\href{https://arxiv.org/abs/2611.15283}{\mbox{arXiv:2611.15283}}}
}

@article{Wootters1998,
  author = {Wootters, William K.},
  title = {Entanglement of Formation of an Arbitrary State of Two Qubits},
  journal = {Physical Review Letters},
  volume = {80},
  pages = {2245--2248},
  year = {1998},
  doi = {10.1103/PhysRevLett.80.2245},
  eprint = {quant-ph/9709029},
  archivePrefix = {arXiv}
}

@article{Seevinck2002,
  author = {Seevinck, Michael and Svetlichny, George},
  title = {{Bell}-type inequalities for partial separability in {$N$}-particle systems and quantum mechanical violations},
  journal = {Physical Review Letters},
  volume = {89},
  pages = {060401},
  year = {2002},
  doi = {10.1103/PhysRevLett.89.060401}
}

@article{Einstein1935,
  author  = {Einstein, Albert and Podolsky, Boris and Rosen, Nathan},
  title   = {Can Quantum-Mechanical Description of Physical Reality Be Considered Complete?},
  journal = {Physical Review},
  volume  = {47},
  number  = {10},
  pages   = {777--780},
  year    = {1935},
  doi     = {10.1103/PhysRev.47.777}
}

@article{Cirelson1980,
  author = {Cirel'son, B. S.},
  title = {Quantum generalizations of {Bell}'s inequality},
  journal = {Letters in Mathematical Physics},
  volume = {4},
  pages = {93--100},
  year = {1980},
  doi = {10.1007/BF00417500}
}

@misc{ZhangGisin2026,
  author = {Zhang, Yu-Xuan},
  title = {{Gisin's Theorem for Genuine Multipartite Nonlocality on a Single Copy}},
  howpublished = {Zenodo preprint},
  year = {2026},
  note = {12 Dec., \doi{10.5281/zenodo.25128581}. 16 Dec. revision, \doi{10.5281/zenodo.25265028}}
}
\endgroup

\clearpage
\appendix

\section*{Appendices}
\addcontentsline{toc}{section}{Appendices}

\numberwithin{equation}{section}
\numberwithin{theorem}{section}
\aliascntresetthe{lemma}
\aliascntresetthe{proposition}
\aliascntresetthe{corollary}
\aliascntresetthe{definition}
\renewcommand{\theHtheorem}{appendix.\thesection.\arabic{theorem}}
\renewcommand{\theHequation}{appendix.\thesection.\arabic{equation}}
\renewcommand{\theHlemma}{\theHtheorem}
\renewcommand{\theHproposition}{\theHtheorem}
\renewcommand{\theHcorollary}{\theHtheorem}
\renewcommand{\theHdefinition}{\theHtheorem}

\section{Lifting conditional tests}\label{app:lift}

In this appendix, we extend the lifting bound of Proposition~\ref{prop:lift} to several sites.
We will use this extension in Appendix~\ref{app:reduce}, where we condition on the outcomes of all the parties in a collection of blocks.

\subsection{Conditioning and the general lifting bound}

Let $h$ specify settings and outcomes on $D\subsetneq V$ and put $U=V\setminus D$.
We write $(h,e)$ for the joint event on disjoint sets of sites, $\varnothing$ for the event specifying no sites and $\neg b$ for all other outcomes at the setting of $b$.

Working with joint probabilities allows us to include the case $P(h)=0$.
For any nonnegative multiple $P$ of a nonsignaling distribution, we define
\begin{equation}\label{eq:fix}
 (P|_h)(e)=P(h,e),\qquad (P|_h)(\varnothing)=P(h).
\end{equation}
By nonsignaling, $P(h)$ is independent of the settings on $U$.
If $P(h)>0$, then $P|_h/P(h)$ is the nonsignaling conditional distribution on $U$.
Otherwise $P|_h$ vanishes.

For a product of nonsignaling responses across a cut of $V$, the restriction remains a product if the cut splits $U$.
If the cut keeps $U$ together, we can only conclude that the restriction is a multiple of a nonsignaling distribution.
By homogeneity, the first bound in Eq.~\eqref{eq:smaller} applies in the former case and the second in both cases.
We expand marginals into complete events by fixing unused settings and summing over their outcomes.

For a quantum state, conditioning on $h$ prepares an unnormalized vector.
We use local orthonormal bases and write $\ket h$ for the tensor product of the selected basis vectors.
Settings remain distinct even if their bases share a vector.
For an unnormalized $\ket R$ we take $p_R(\varnothing)=\norm{\ket R}^2$.
With $\id_U$ the identity on $\HS_U$, the Born rule gives
\begin{equation}\label{eq:born}
 \ket{R_h}=(\bra h\otimes\id_U)\ket R,\qquad
 p_R(h)=\norm{\ket{R_h}}^2,\qquad p_R|_h=p_{R_h}.
\end{equation}

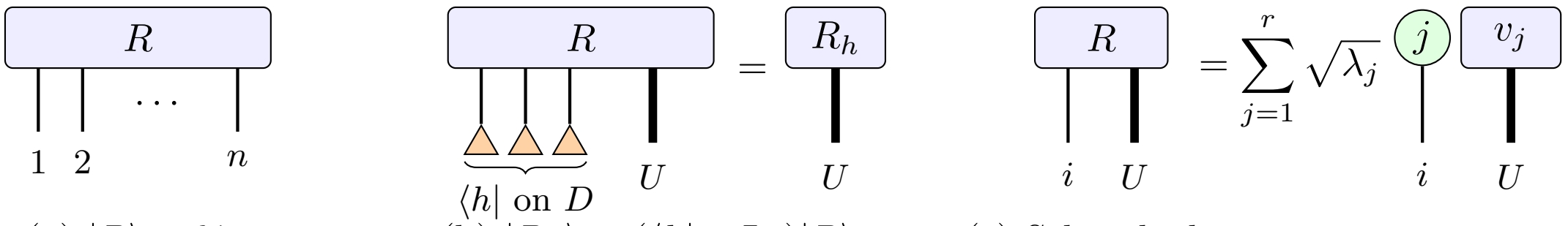
\begin{figure}[!ht]
\centering
\begin{tikzpicture}[
  tensor/.style={draw,rounded corners=2pt,fill=blue!7,minimum height=5.5mm,inner sep=1pt},
  vec/.style={draw,circle,fill=green!12,minimum size=5mm,inner sep=0pt},
  bra/.style={draw,fill=orange!35,isosceles triangle,isosceles triangle apex angle=60,
              shape border rotate=90,minimum size=2.6mm,inner sep=0pt},
  leg/.style={thick},
  fat/.style={line width=2.2pt},
  every node/.style={font=\small}]
\node[tensor,minimum width=24mm] at (0,0) {$R$};
\foreach \x/\l in {-0.9/1,-0.5/2,0.9/n}{
  \draw[leg] (\x,-0.28)--(\x,-0.85) node[below=1pt,font=\footnotesize]{$\l$};}
\node at (0.2,-0.6) {$\cdots$};
\node at (0,-1.85) {(a) $\ket R\in\HS_V$};
\begin{scope}[xshift=4.0cm]
\node[tensor,minimum width=24mm] at (0,0) {$R$};
\foreach \x in {-0.9,-0.5,-0.1}{
  \draw[leg] (\x,-0.28)--(\x,-0.78); \node[bra,anchor=apex] at (\x,-0.78) {};}
\draw[decorate,decoration={brace,amplitude=3pt,mirror}] (-1.05,-1.12)--(0.05,-1.12)
  node[midway,below=2pt,font=\footnotesize]{$\bra h$ on $D$};
\draw[fat] (0.65,-0.28)--(0.65,-0.95) node[below=1pt,font=\footnotesize]{$U$};
\node at (1.55,-0.3) {$=$};
\node[tensor,minimum width=9mm] at (2.3,0) {$R_h$};
\draw[fat] (2.3,-0.28)--(2.3,-0.95) node[below=1pt,font=\footnotesize]{$U$};
\node at (0.6,-1.85) {(b) $\ket{R_h}=(\bra h\otimes\id_U)\ket R$};
\end{scope}
\begin{scope}[xshift=8.7cm]
\node[tensor,minimum width=12mm] at (0,0) {$R$};
\draw[leg] (-0.3,-0.28)--(-0.3,-0.95) node[below=1pt,font=\footnotesize]{$i$};
\draw[fat] (0.3,-0.28)--(0.3,-0.95) node[below=1pt,font=\footnotesize]{$U$};
\node at (1.7,-0.3) {$=\displaystyle\sum_{j=1}^{r}\sqrt{\lambda_j}$};
\node[vec] (e) at (2.9,0) {$j$};
\draw[leg] (e.south)--(2.9,-0.95) node[below=1pt,font=\footnotesize]{$i$};
\node[tensor,minimum width=9mm] at (3.7,0) {$v_j$};
\draw[fat] (3.7,-0.28)--(3.7,-0.95) node[below=1pt,font=\footnotesize]{$U$};
\node at (1.75,-1.85) {(c) Schmidt decomposition across $i\mid U$};
\end{scope}
\end{tikzpicture}
\caption{Tensor-network notation.
Boxes are vectors and legs are sites; a thick leg stands for a group of sites.
(a)~An unnormalized vector on $V$.
(b)~Capping the legs in $D$ with the bras of an event $h$ gives the conditional vector on $U$, with $p_R(h)=\norm{\ket{R_h}}^2$.
(c)~Schmidt decomposition across $i\mid U$.
Capping leg $i$ with the leading outcome $\zeta$ (the bra $\bra1$) gives $\sqrt{\lambda_1}\ket y$, and capping it with $\bra j$ gives $\sqrt{\lambda_j}\ket{v_j}$.}
\label{fig:notation}
\end{figure}

We single out one outcome of a Schmidt measurement.
For a nonzero $\ket R$ on $\{i\}\cup U$, let $\rho=\operatorname{Tr}_U\ket R\bra R$ have positive eigenvalues $\lambda_1\ge\cdots\ge\lambda_r>0$.
In an eigenbasis $Z$ starting with a $\lambda_1$-eigenvector, we call $\zeta=(1 | Z)$ a \emph{leading outcome}.
It prepares $\ket{R_\zeta}=\sqrt{\lambda_1}\ket y$ with $\ket y$ a unit leading Schmidt vector on $U$ across $i\mid U$ (Fig.~\ref{fig:notation}).

To lift a test from $U$ to $V$, we need one reference vector for each site in $D$.
Let $\ket R$ be a vector on $V$ and $h$ a complete event on $\varnothing\ne D\subsetneq V$ preparing $\ket x=\ket{R_h}\ne0$ on $U$.
For $i\in D$, write $h_i$ and $h_{-i}$ for the restrictions of $h$ to $i$ and $D\setminus\{i\}$.
Choose a leading outcome $\zeta_i$ of $\ket{R_{h_{-i}}}$ across $i\mid U$ and denote the corresponding Schmidt vector on $U$ by $\ket{y_i}$.

\begin{lemma}[Lifting several sites]\label{lem:multi}
Let $(E,C,g)$ be a test on $U$ with $\ket{(y_i)_g}\ne0$ for every $i\in D$.
For any $\delta>0$ we can add finitely many local bases and construct a sum $C'$ such that $(h,E)$, $C'$ and $(h,g)$ form a test on $V$ and
\begin{equation}\label{eq:multi}
 C'(p_R)\le C(p_x)+\sum_{i\in D}\ell_g(x,y_i)+\delta .
\end{equation}
\end{lemma}

For $D=\{i\}$, Lemma~\ref{lem:multi} reduces to Proposition~\ref{prop:lift}.
In Appendix~\ref{app:reduce} we will also need the overlap of the lifted test with a prescribed reference vector $\ket Y$.
If $\ket{Y_{h,g}}\ne0$, Eq.~\eqref{eq:overlap} gives
\begin{equation}\label{eq:outer}
 \ell_{(h,g)}(R,Y)=\ell_g(x,Y_h).
\end{equation}

\subsection{Two lemmas on one site}

The main step is to bound the extra probability $P(h,g)$ when the cut leaves $U$ on one side.
We first treat a single site $i$ on the opposite side.
Let $\ket R$ be a vector on $\{i\}\cup U$, write $P_i$ for the marginal at $i$, and let $a,b$ denote outcomes at $i$ with their settings understood.
The first lemma compares the probability of $(a,g)$ with the probability of missing $b$.

\begin{lemma}[Comparison]\label{lem:comparison}
Let $g$ be an event on a proper subset of $U$ and let $a,b$ be outcomes at $i$ with $\ket{R_{b,g}}\ne0$.
With finitely many additional local bases on $U$ we can construct a sum $J_{a,b;g}$ of probabilities such that
\begin{equation}\label{eq:comparison}
 P(a,g)\le P_i(\neg b)+J_{a,b;g}(P)\quad(P\in\NS(\{i\}\cup U)),\qquad
 J_{a,b;g}(p_R)=\ell_g(R_a,R_b).
\end{equation}
\end{lemma}

To construct $J_{a,b;g}$ we use local measurements to distinguish $\ket{R_{b,g}}$ from the component of $\ket{R_{a,g}}$ orthogonal to it~\cite{Walgate2000}.
We still have to control $P_i(\neg b)$.
The next lemma explains the advantage of choosing $b$ to be the leading outcome.

\begin{lemma}[Chains]\label{lem:chain}
Let $Z$ be an eigenbasis setting of $\rho=\operatorname{Tr}_U\ket R\bra R$ with leading outcome $\zeta$ and eigenvalues $\lambda_1\ge\cdots\ge\lambda_r>0$, followed by any zeros.
\begin{enumerate}[label=(\alph*)]
\item For every integer $N\ge2$ there are finitely many local bases and a sum $L_N$ of probabilities such that $P_i(\neg\zeta)\le L_N(P)$ on products of nonsignaling distributions across $i\mid U$ and their mixtures, while
 \begin{equation}\label{eq:chain}
 L_N(p_R)\le N\sin^2\!\left(\frac{\pi}{2N}\right)\sum_{j=2}^r\lambda_j
 \le\frac{\pi^2}{4N}\sum_{j=2}^r\lambda_j .
 \end{equation}
\item There is a sum $\widetilde L_2$ with the same property such that
 \begin{equation}\label{eq:two-step}
 \widetilde L_2(p_R)=\sum_{j=2}^r\frac{2\lambda_j^{3/2}}
 {\sqrt{\lambda_1}+\sqrt{\lambda_j}}
 \le\frac{2}{\sqrt{\lambda_1}}\left(\sum_{j=2}^r\lambda_j\right)^{3/2}.
 \end{equation}
\end{enumerate}
\end{lemma}

Part~(a) uses a sequence of comparisons in the spirit of chained Bell inequalities~\cite{BraunsteinCaves1990,Barrett2006}.
For fixed $\ket R$ we can make the quantum value arbitrarily small by increasing $N$.
In Appendix~\ref{app:tree} we will instead use part~(b), where two steps suffice because $\lambda_1$ grows while $\sum_{j>1}\lambda_j$ stays bounded.

\subsection{Proof of Lemma~\ref{lem:multi} and Proposition~\ref{prop:lift}}

\begin{proof}
For each $i\in D$, we apply the two lemmas to the state $\ket{R_{h_{-i}}}$.
Lemma~\ref{lem:comparison} compares $h_i$ with $\zeta_i$, and Lemma~\ref{lem:chain}(a) gives a sum $L_i$ of quantum value less than $\delta/|D|$.
We retain the original settings, use the same Schmidt setting in both lemmas and give all other new settings distinct labels.
We claim that the required sum is
\begin{equation}\label{eq:lift-sum}
 C'(P)=C(P|_h)+\sum_{i\in D}(L_i+J_{h_i,\zeta_i;g})(P|_{h_{-i}}).
\end{equation}
We verify the two inequalities in Definition~\ref{def:test}.
For every nonsignaling $P$, the second inequality in Eq.~\eqref{eq:smaller} gives $P(h,E)\le C(P|_h)+P(h,g)$.
For a product across a cut splitting $U$, the first inequality already gives $P(h,E)\le C(P|_h)$.

It remains to consider a product across a cut that keeps $U$ together.
Choose $i\in D$ on the opposite side from $U$.
Conditioning on $h_{-i}$ leaves a product $Q=P|_{h_{-i}}$ across $i\mid U$, so Lemmas~\ref{lem:comparison} and~\ref{lem:chain} give
\begin{equation}
 P(h,g)=Q(h_i,g)\le Q_i(\neg\zeta_i)+J_{h_i,\zeta_i;g}(Q)
 \le (L_i+J_{h_i,\zeta_i;g})(Q).
\end{equation}
The choice of $i$ may depend on the cut.
Since Eq.~\eqref{eq:lift-sum} includes the nonnegative contributions from every $i\in D$, we have $P(h,E)\le C'(P)$ for each product and hence for every mixture.

Finally, on $\ket{R_{h_{-i}}}$ the outcomes $h_i$ and $\zeta_i$ prepare $\ket x$ and a nonzero multiple of $\ket{y_i}$, respectively.
The scalar multiplying $\ket{y_i}$ cancels in Eq.~\eqref{eq:overlap}.
Thus $J_{h_i,\zeta_i;g}$ contributes $\ell_g(x,y_i)$ by Eq.~\eqref{eq:comparison}, while the $L_i$ contribute less than $\delta$ in total.
Together with $p_R|_h=p_x$, this proves Eq.~\eqref{eq:multi}.
\end{proof}

\subsection{Proof of Lemma~\ref{lem:comparison}}

The idea is to isolate the part of $\ket{R_{a,g}}$ parallel to $\ket{R_{b,g}}$ using local measurements on the sites left unspecified by $g$.
Write $\ket u=\ket{R_{a,g}}$, $\ket v=\ket{R_{b,g}}$ and $\ket u=\alpha\ket v+\ket{u_\perp}$ with $\langle v\vert u_\perp\rangle=0$.
Our target quantum value is $\ell_g(R_a,R_b)=|\alpha|^2\norm{\ket v}^2$.

We use the local discrimination protocol of Walgate et~al.~\cite{Walgate2000} for the orthogonal vectors $\ket v$ and $\ket{u_\perp}$.
Fix an order on the sites of $U$ outside $g$ and trace $\ket{u_\perp}\bra v$ down to the first of them.
The resulting matrix is traceless, so it has an orthonormal basis with zero diagonal~\cite{Davis1971}.
In that basis the two conditional vectors are orthogonal for each outcome.
Iterating this procedure gives a tree of measurements.
We partition its leaves into two sets $\mathcal A$ and $\mathcal R$ on which the amplitudes of $\ket{u_\perp}$ and $\ket v$, respectively, vanish.
A leaf on which both vanish may be assigned to either set.
If $\ket{u_\perp}=0$, we take all leaves to be in $\mathcal A$.

In the discrimination protocol the choice of basis at each node depends on the earlier outcomes.
To use these bases in a Bell experiment, we include the basis at each internal node as a separate setting in advance~\cite{Acin2015}.
A path to a leaf then specifies an ordinary joint event.
Let $P(a,g,\mathcal A)$ denote the sum of the corresponding probabilities over $\mathcal A$, and similarly for $\mathcal R$.
At each node of the last measurement, summing over its outcomes removes its setting by nonsignaling.
Repeating this step back to the root gives $P(a,g,\mathcal A)+P(a,g,\mathcal R)=P(a,g)$.
We define
\begin{equation}\label{eq:j}
 J_{a,b;g}(P)=P(a,g,\mathcal A)+P(b,g,\mathcal R).
\end{equation}
For $\ket R$ the second term vanishes.
On $\mathcal A$ the amplitudes of $\ket u$ agree with those of $\alpha\ket v$, and these leaves carry the entire squared norm of $\ket v$.
The first term therefore equals $|\alpha|^2\norm{\ket v}^2$, as required.

For a general nonsignaling correlation $P$, the marginal $P(g,\mathcal R)$ is the same at the settings of $a$ and $b$.
Consequently,
\begin{equation}
 P(a,g)-J_{a,b;g}(P)
 =P(a,g,\mathcal R)-P(b,g,\mathcal R)
 \le P(g,\mathcal R)-P(b,g,\mathcal R)
 =P(\neg b,g,\mathcal R)\le P_i(\neg b),
\end{equation}
where the last step includes all leaves and sums over all outcomes at the settings specified by $g$.

\subsection{Proof of Lemma~\ref{lem:chain}}

We use Lemma~\ref{lem:comparison} to bound $P_i(\neg\zeta)$ by comparing each of the other positive-eigenvalue outcomes at $Z$ with $\zeta$ in $N$ steps.
For $j=2,\ldots,r$, choose a sequence of distinguished outcomes from $d_0=(j | Z)$ to $d_N=\zeta$, with a new setting for each intermediate outcome.
For the step from $d_k$ to $d_{k+1}$, include in $L_N$ the sum $J_{a,d_k;\varnothing}$ for every outcome $a\ne d_{k+1}$ at the next setting.
We choose the intermediate directions in the Schmidt support and complete them to local bases, so $\ket{R_{d_k}}\ne0$ as required by Lemma~\ref{lem:comparison}.
We also include once the probability of each outcome at $Z$ with eigenvalue zero.

\emph{Validity.}
On a product across $i\mid U$ we decompose the response at $i$ into deterministic assignments to all its settings~\cite{Fine1982,Brunner2014}.
Let $P$ be one product term with a deterministic response at $i$.
Suppose the assignment returns $j$ at $Z$, with $2\le j\le r$.
It selects $d_0$ and cannot select $d_N$, since these are distinct outcomes of the same setting.
At the first step where it misses $d_{k+1}$, it selects $d_k$ and some $a\ne d_{k+1}$ at the next setting.
Then $P_i(\neg d_k)=0$ and $P_i(a)$ is the full mass of the term.
By Eq.~\eqref{eq:comparison}, $J_{a,d_k;\varnothing}$ alone bounds this mass.
Responses returning a zero-eigenvalue outcome are covered by the corresponding terms.
Averaging proves $P_i(\neg\zeta)\le L_N(P)$.

\emph{Quantum value.}
It remains to choose the intermediate directions so that the sum of the quantum contributions is small.
We use the arc $\ket{d(\theta)}=\cos\theta\,\ket j+\sin\theta\,\ket1$.
For a step from $\ket d=\ket{d(\theta)}$ to $\ket{d'}=\ket{d(\theta')}$, Eq.~\eqref{eq:born} gives $\langle R_d\vert R_a\rangle=\bra a\rho\ket d$.
Summing Eq.~\eqref{eq:overlap} over all outcomes except $d'$ projects $\rho\ket d$ onto the orthogonal complement of $\ket{d'}$.
Since $\rho\ket d$ lies in the same plane, the quantum value of the step is
\begin{equation}\label{eq:angle}
 \sum_{a\ne d'}\frac{|\bra a\rho\ket d|^2}{\bra d\rho\ket d}
 =\frac{(\lambda_j\cos\theta\sin\theta'-\lambda_1\sin\theta\cos\theta')^2}
 {\lambda_j\cos^2\theta+\lambda_1\sin^2\theta}.
\end{equation}
The numerator vanishes when $\ket{d'}$ points along $\rho\ket d$, as in Hardy's ladder~\cite{Boschi1997,Portmann2012}.
Let $\phi(\theta)$ denote the angle of $\rho\ket d$ on this arc.
It satisfies $\tan\phi=(\lambda_1/\lambda_j)\tan\theta$ for $\theta<\pi/2$ and $\phi(\pi/2)=\pi/2$, so $\phi(\theta)\ge\theta$.
Since $\phi(0)=0$, iterating $\phi$ alone would leave the sequence at its starting point.
To reach $\pi/2$ in $N$ steps, we use the equally spaced angles as lower bounds.
More precisely, we set
\begin{equation}
 \theta_0=0,\qquad
 \theta_{k+1}=\max\{\phi(\theta_k),(k+1)\pi/(2N)\},
\end{equation}
so that $\theta_N=\pi/2$.
If $\theta_{k+1}=\phi(\theta_k)$, the step contributes zero.
Otherwise, $\theta_k\ge k\pi/(2N)$ implies $\theta'-\theta\le\pi/(2N)$.
Since $\theta'\ge\phi(\theta)$ and $\lambda_1\ge\lambda_j$,
\begin{equation}
 0\le\lambda_j\cos\theta\sin\theta'-\lambda_1\sin\theta\cos\theta'
 \le\lambda_j\sin(\theta'-\theta),
\end{equation}
and the denominator in Eq.~\eqref{eq:angle} is at least $\lambda_j$.
Thus each step contributes at most $\lambda_j\sin^2(\pi/(2N))$.
The zero-eigenvalue outcomes contribute zero on $\ket R$, and summing over $k$ and $j$ proves Eq.~\eqref{eq:chain}.

\emph{Two steps.}
For part~(b) there is only one intermediate angle.
We choose it so that the two contributions in Eq.~\eqref{eq:angle} are equal, giving $\tan^2\theta=\sqrt{\lambda_j/\lambda_1}$.
Each step then contributes $\lambda_j^{3/2}/(\sqrt{\lambda_1}+\sqrt{\lambda_j})$.
Summing over $j$ gives the equality in Eq.~\eqref{eq:two-step}.
The bound follows from $\sum_{j>1}\lambda_j^{3/2}\le(\sum_{j>1}\lambda_j)^{3/2}$, and the validity argument is unchanged.

\section{Reduction to fewer sites}\label{app:reduce}

In this appendix, we show how a test on fewer sites gives a test on the full system when $\ket{Y_\perp}=0$ (Proposition~\ref{prop:reduce}).
We first construct the product measurements used both here and in Appendix~\ref{app:tree}.

\subsection{The block expansion and local zeros}\label{app:zeros}

Let $\ket\chi,\ket Y$ satisfy the hypotheses of part~(ii) of $\mathbb{S}(n)$ on $n$ sites, and suppose that $\ket\chi$ factors.
We begin by describing the components of $\ket Y$ relative to the factors of $\ket\chi$.
The component $\ket{Y_\perp}$ in Eq.~\eqref{eq:allblocks} will determine which construction applies.

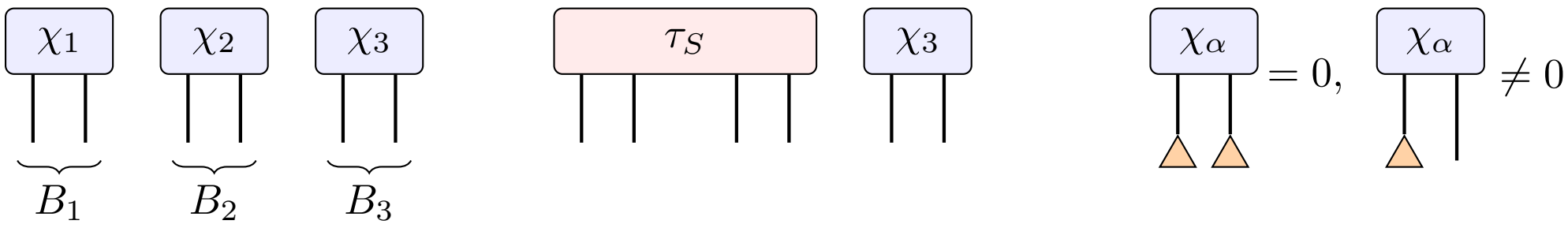
\begin{figure}[!ht]
\centering
\begin{tikzpicture}[
  tensor/.style={draw,rounded corners=2pt,fill=blue!7,minimum height=5.5mm,inner sep=1pt},
  tau/.style={draw,rounded corners=2pt,fill=red!8,minimum height=5.5mm,inner sep=1pt},
  bra/.style={draw,fill=orange!35,isosceles triangle,isosceles triangle apex angle=60,
              shape border rotate=90,minimum size=2.6mm,inner sep=0pt},
  leg/.style={thick},
  every node/.style={font=\small}]
\foreach \c/\lab in {0/1,1.3/2,2.6/3}{
  \node[tensor,minimum width=9mm] at (\c,0) {$\chi_{\lab}$};
  \draw[leg] (\c-0.22,-0.28)--(\c-0.22,-0.85);
  \draw[leg] (\c+0.22,-0.28)--(\c+0.22,-0.85);
  \draw[decorate,decoration={brace,amplitude=3pt,mirror}] (\c-0.35,-1.0)--(\c+0.35,-1.0) node[midway,below=2pt]{$B_{\lab}$};}
\node at (1.3,-1.85) {(a) $\ket\chi=\bigotimes_\alpha\ket{\chi_\alpha}$};
\begin{scope}[xshift=4.6cm]
\node[tau,minimum width=22mm] at (0.65,0) {$\tau_S$};
\foreach \x in {-0.22,0.22,1.08,1.52}{\draw[leg] (\x,-0.28)--(\x,-0.85);}
\node[tensor,minimum width=9mm] at (2.6,0) {$\chi_3$};
\draw[leg] (2.38,-0.28)--(2.38,-0.85); \draw[leg] (2.82,-0.28)--(2.82,-0.85);
\node at (1.3,-1.85) {(b) the term $S=\{1,2\}$ of $\ket Y$};
\end{scope}
\begin{scope}[xshift=9.6cm]
\node[tensor,minimum width=9mm] at (0,0) {$\chi_\alpha$};
\draw[leg] (-0.22,-0.28)--(-0.22,-0.78); \node[bra,anchor=apex] at (-0.22,-0.78) {};
\draw[leg] (0.22,-0.28)--(0.22,-0.78); \node[bra,anchor=apex] at (0.22,-0.78) {};
\node at (0.85,-0.3) {$=0,$};
\node[tensor,minimum width=9mm] at (1.9,0) {$\chi_\alpha$};
\draw[leg] (1.68,-0.28)--(1.68,-0.78); \node[bra,anchor=apex] at (1.68,-0.78) {};
\draw[leg] (2.12,-0.28)--(2.12,-1.0);
\node at (2.75,-0.3) {$\ne0$};
\node at (1.2,-1.85) {(c) local zeros $\bra{b_\alpha}$};
\end{scope}
\end{tikzpicture}
\caption{Biseparable targets.
(a)~The finest factorization of $\ket\chi$ into blocks.
(b)~A term $\ket{\tau_S}\otimes\ket{\chi_{S^c}}$ of Eq.~\eqref{eq:blocks}; $\ket{\tau_S}$ is orthogonal to $\ket{\chi_\alpha}$ on every block $\alpha\in S$ and may be entangled across these blocks.
(c)~Lemma~\ref{lem:zeros}: the product bra $\bra{b_\alpha}$ annihilates $\ket{\chi_\alpha}$, while contracting $\ket{\chi_\alpha}$ with all but one of its local bras gives a nonzero vector.}
\label{fig:blocks}
\end{figure}

Rescaling $\ket\chi$ only changes the coefficient $z$ and an overall scalar.
We therefore normalize $\ket\chi$ and write its factorization over the finest partition into blocks $B_1,\ldots,B_m$ as
\begin{equation}
 \ket{\chi}=\bigotimes_{\alpha=1}^m\ket{\chi_\alpha},\qquad m\ge2,
\end{equation}
where each factor is a unit vector that admits no further factorization.
Every tensor factor of $\ket{\chi}$ is a product of whole blocks, up to a scalar~\cite{ChenDjokovicFactors2015}.
For $J\subseteq[m]=\{1,\ldots,m\}$ we write $\ket{\chi_J}=\bigotimes_{\alpha\in J}\ket{\chi_\alpha}$.
Resolving the identity on each block into the projection onto $\ket{\chi_\alpha}$ and its orthogonal complement gives the orthogonal expansion (Fig.~\ref{fig:blocks})
\begin{equation}\label{eq:blocks}
 \ket{Y}=\sum_{S\in\mathcal S}\ket{\tau_S}\otimes\ket{\chi_{S^c}},
 \qquad
 0\ne\ket{\tau_S}\in\bigotimes_{\alpha\in S}(\C\ket{\chi_\alpha})^\perp,
\end{equation}
where $\mathcal S$ indexes the nonzero terms and complements are taken in $[m]$.
Each $S$ records precisely the blocks on which the term lies in the orthogonal complement of the corresponding factor of $\ket\chi$.
Orthogonality to $\ket\chi$ excludes $S=\varnothing$.
Moreover, the sets in $\mathcal S$ cover $[m]$, since a block omitted from every $S$ would give a common tensor factor.

To isolate the different terms, we need a product bra on each block that annihilates $\ket{\chi_\alpha}$.
We call such a bra a \emph{local zero}.
The following lemma allows us to choose the local zeros simultaneously for all $S\in\mathcal S$.

\begin{lemma}[Local zeros]\label{lem:zeros}
There are product bras $\bra{b_\alpha}=\bigotimes_{k\in B_\alpha}\bra{\beta_k}$ with unit local factors such that
\begin{equation}\label{eq:zeros}
 \langle b_\alpha\vert\chi_\alpha\rangle=0,\qquad
 \left(\bigotimes_{\alpha\in S}\bra{b_\alpha}\right)\ket{\tau_S}
 \ne0\quad(S\in\mathcal S),
\end{equation}
and for every $k\in B_\alpha$, contracting $\ket{\chi_\alpha}$ with all local bras of $\bra{b_\alpha}$ except $\bra{\beta_k}$ gives a nonzero vector at $k$.
\end{lemma}

The last condition lets us vary a block amplitude by changing the measurement at a single site.
To see the significance of the other conditions, apply $\bigotimes_\alpha\bra{b_\alpha}$ to Eq.~\eqref{eq:blocks}.
Every term retaining a factor $\ket{\chi_\alpha}$ vanishes.
The only possible contribution comes from $\ket{\tau_{[m]}}=\ket{Y_\perp}$, and Eq.~\eqref{eq:zeros} ensures that this contribution is nonzero whenever $[m]\in\mathcal S$.
Thus $\ket{Y_\perp}=0$ is equivalent to $[m]\notin\mathcal S$.

\begin{proof}[Proof of Lemma~\ref{lem:zeros}]
The product vectors orthogonal to a given vector span its orthogonal complement~\cite{ChenDjokovic2015}.
This gives a choice of bras with nonzero overlap for each $\ket{\tau_S}$ separately.
Our task is to find one choice that works for every $S$ and leaves a nonzero vector whenever we omit a local bra.
We parametrize the local zeros on each block so that a single polynomial condition suffices for all these requirements.

For one block with state $\ket u$, we regard the entries of the local bras as independent complex variables.
Contracting $\ket u$ with these bras gives a polynomial $F$ homogeneous of degree one in the variables of each site.
In any factorization of $F$, the highest and lowest degrees in the variables of a given site add under multiplication.
Since these degrees agree for $F$, they must agree for each factor.
Moreover, their value for $F$ is one, so the variables of each site can occur in only one factor.
A nontrivial factorization would therefore partition the sites, and comparing coefficients would give a product decomposition of $\ket u$ across the same cut~\cite{ChenDjokovicFactors2015}.
Thus $F$ is irreducible, including when the block consists of a single site.

We can now parametrize a set of zeros of $F$.
Choose an entry $s$ on which $F$ depends and collect the remaining variables in $y$.
Write $F=A(y)s+B(y)$ and set $s=-B(y)/A(y)$ wherever $A(y)\ne0$.
If a polynomial $G=C(y)s+D(y)$ vanishes identically after this substitution, then $AD=BC$, so $AG=CF$.
Since $F$ is irreducible and does not divide $A$, it divides $G$.
In particular, if $G$ is a nonzero amplitude polynomial for another vector on the block, then $G$ has the same multidegree as $F$.
It can therefore vanish identically under the substitution only if that vector is proportional to $\ket u$.
It follows that the product bras in this parametrization span the annihilator of $\ket u$.

The condition on omitting a bra has a similar interpretation.
For each site, choose a variable for which the partial derivative of $F$ is a nonzero polynomial.
We differentiate before substituting for $s$.
The derivative has lower degree than $F$, so the divisibility argument shows that it remains nonzero as a rational function after substitution.
Its value is a component of the vector obtained by omitting the bra at that site.
To allow normalization, we also require one free entry at each site to be nonzero, which is possible since every local dimension is at least two.

Finally, we use independent variables on different blocks.
On each block, the bras constructed above restrict to a spanning set of the dual of $(\C\ket{\chi_\alpha})^\perp$.
For each $S$, some tensor product of these bras therefore has nonzero overlap with $\ket{\tau_S}$.
Each required amplitude is thus a nonzero rational function.
Multiplying the numerators and denominators of all these functions, including the derivatives and the free entries, gives a single nonzero polynomial.
If its degree in each variable is at most $q$, successive univariate interpolation gives a nonzero value on the grid with entries in $\{1,\ldots,q+1\}$.
This yields one choice satisfying all conditions, which are preserved when we normalize the local bras.
\end{proof}

\subsection{A measurement on the discarded blocks}\label{sec:reduce}

We now assume that $\ket{Y_\perp}=0$.
Our goal is to measure a collection of blocks and apply Lemma~\ref{lem:multi} to the remaining sites.
The difficulty is that Eq.~\eqref{eq:multi} involves a different reference vector for each measured site, in addition to the conditional reference in Eq.~\eqref{eq:outer}.
We will choose the measurements so that all these vectors approach the same ray.
A single test on the remaining sites will then control every overlap.

Let $J\subset[m]$ be a nonempty proper subset indexing the blocks we retain.
Write $U=\bigcup_{\alpha\in J}B_\alpha$, $D=V\setminus U$ and $\ket v=\ket{\chi_J}$.
We first describe a family of measurements on $D$ for a given $J$.

On each discarded block, omit one of the local bras in $\bra{b_\alpha}$.
By Lemma~\ref{lem:zeros}, contracting $\ket{\chi_\alpha}$ with the remaining bras gives a nonzero vector $\ket u$ at the omitted site.
Replacing the omitted bra by $\bra u/\langle u\vert u\rangle$ gives a product bra $\bra{b'_\alpha}$ with $\langle b'_\alpha\vert\chi_\alpha\rangle=1$.
For positive integer weights $w_\alpha$ on all blocks, nonzero scalars $c_\alpha$ on the discarded blocks and $t>0$, set
\begin{equation}\label{eq:contraction}
 L(t)=\bigotimes_{\alpha\notin J}
       \bigl(\bra{b'_\alpha}+c_\alpha t^{w_\alpha}\bra{b_\alpha}\bigr).
\end{equation}
Each factor in $L(t)$ is a product bra, since its two terms agree at all but one site.
The choice of $\bra{b'_\alpha}$ and the identity $\langle b_\alpha\vert\chi_\alpha\rangle=0$ ensure that $L(t)\ket\chi=\ket v$ for every $t$.
To see how $L(t)$ acts on $\ket Y$, we write
\begin{equation}
 L(t)\ket{Y}=A(t)\ket{v}+\ket{N(t)},\qquad \langle v\vert N(t)\rangle=0 .
\end{equation}
A term of Eq.~\eqref{eq:blocks} contributes to $A(t)$ if $S\cap J=\varnothing$ and to $\ket{N(t)}$ otherwise.
It has degree at most $w(S\setminus J)$ in $t$, where $w(S)=\sum_{\alpha\in S}w_\alpha$.
We want the component along $\ket v$ to dominate as $t\to\infty$, while the leading coefficient of $\ket{N(t)}$ provides a second vector on $U$.
Let $M=\max_{S\in\mathcal S}w(S)$ and $d=M-w(J)$.
For each discarded block $\alpha$, denote by $a_\alpha$ the contribution to $a$ in Eq.~\eqref{eq:degrees} from terms with $\alpha\in S$.
The following lemma specifies the choices we need.

\begin{lemma}[Leading terms]\label{lem:leading}
If $[m]\notin\mathcal S$, we can choose $J$, the weights $w_\alpha$ and the coefficients $c_\alpha$ such that $0\le d<M$,
\begin{equation}\label{eq:degrees}
 t^{-M}A(t)\longrightarrow a\ne0,\qquad
 t^{-d}\ket{N(t)}\longrightarrow\ket{\eta},\qquad
 \left(\bigotimes_{\alpha\in J}
  (\id-\ket{\chi_\alpha}\bra{\chi_\alpha})\right)\ket{\eta}\ne0
\end{equation}
as $t\to\infty$, and $a_\alpha\ne0$ for every $\alpha\notin J$.
\end{lemma}

\subsection{Proof of Proposition~\ref{prop:reduce}}

Assuming Lemma~\ref{lem:leading}, we show how a test on the retained sites gives a test on all $n$ sites.
We defer the proof of the lemma to Section~\ref{app:weights}.
Fix $J$, the weights and the coefficients as in the lemma.
These choices determine $\ket\eta$ and $\ket v$ independently of $\varepsilon$ and the test.

\emph{The retained sites.}
By Eq.~\eqref{eq:degrees}, $\ket\eta$ is nonzero and orthogonal to $\ket v$.
Every tensor factor of $\ket v$ contains at least one whole block.
The projection in Eq.~\eqref{eq:degrees} annihilates any vector sharing such a factor with $\ket v$, but its action on $\ket\eta$ is nonzero.
Thus $\ket\eta$ and $\ket v$ have no common tensor factor.
Fix $0<\varepsilon<1$ and suppose there exist $s\in\C$ and a test $(E,C,g)$ on $U$ with $\ket{v_g}\ne0$ such that
\begin{equation}
 \ket X=\ket\eta+s\ket v,\qquad
 C(p_X)+\ell_g(X,v)<\frac{\varepsilon}{2n}p_X(E).
\end{equation}
We fix the test and all its settings before choosing $t$.

\emph{Preparing the target.}
We want the conditional vector on $U$ to approach the direction of $\ket X$.
To replace $A(t)$ by $st^d$ in the contraction, we use $L(t)\ket\chi=\ket v$ and set
\begin{equation}\label{eq:cancel}
 \ket{R}=\ket{Y}+\bigl(s t^d-A(t)\bigr)\ket{\chi},\qquad
 L(t)\ket{R}=\ket{N(t)}+s t^d\ket{v}.
\end{equation}
Since $d<M$, the coefficient of $\ket{\chi}$ is nonzero for all sufficiently large $t$.
Normalizing the local bras in $L(t)$ gives an event $h$ on $D$.
For $i\in D$ let $\ket{y_i}$ be a leading Schmidt vector of $\ket{R_{h_{-i}}}$ on $U$.
Writing $[u]$ for the ray of a nonzero vector $\ket{u}$, we claim
\begin{equation}\label{eq:rays}
 [R_h]\longrightarrow[X],\qquad
 [Y_h]\longrightarrow[v],\qquad
 [y_i]\longrightarrow[v]\quad(i\in D).
\end{equation}
The first two limits follow from Eqs.~\eqref{eq:degrees} and~\eqref{eq:cancel}.
For the third, fix $i\in B_\alpha$ with $\alpha\notin J$.
We first omit the entire factor of $B_\alpha$ from $L(t)$ and compute the coefficient of $t^M$ in the resulting contraction of $\ket R$.

In the contribution from $\ket Y$, every term with $\alpha\in S$ now has degree at most $w(S)-w_\alpha<M$.
The other terms retain the factor $\ket{\chi_\alpha}$, so their coefficient at degree $M$ is $(a-a_\alpha)\ket{\chi_\alpha}\otimes\ket v$.
The term added in Eq.~\eqref{eq:cancel} contributes $-a\ket{\chi_\alpha}\otimes\ket v$ at the same degree.
The total coefficient is therefore $-a_\alpha\ket{\chi_\alpha}\otimes\ket v\ne0$.
This is where we use the condition $a_\alpha\ne0$ for each discarded block.

We now contract the sites in $B_\alpha$ other than $i$ with their normalized bras, which approach the corresponding factors of $\bra{b_\alpha}$ up to phases.
By Lemma~\ref{lem:zeros}, this gives a nonzero vector at $i$ in the limit.
Hence the normalized reduced state of $\ket{R_{h_{-i}}}$ on $U$ converges to $\ket{v}\bra{v}$, and every leading eigenvector approaches $[v]$.

\emph{Lifting.}
The limits in Eq.~\eqref{eq:rays} allow us to evaluate all the overlaps using the same pair $\ket X,\ket v$.
Indeed, with $\ket x=\ket{R_h}$, Eqs.~\eqref{eq:overlap} and~\eqref{eq:rays} give
\begin{equation}\label{eq:ratio}
 \frac{C(p_x)+\ell_g(x,Y_h)+\sum_{i\in D}\ell_g(x,y_i)}{p_x(E)}
 \ \longrightarrow\
 \frac{C(p_X)+(|D|+1)\ell_g(X,v)}{p_X(E)}
 <\frac{\varepsilon}{2}.
\end{equation}

The ratio is invariant under rescaling any of the vectors.
On unit representatives the denominators stay away from zero, since $\ket{v_g}\ne0$ and $p_X(E)>0$.
The strict inequality uses $|D|+1\le n$ and $C(p_X)\ge0$.
We may therefore fix a finite $t$ for which the ratio on the left is below $3\varepsilon/4$ and all reference vectors remain nonzero after $g$.
Apply Lemma~\ref{lem:multi} with $\delta<\varepsilon p_x(E)/4$.
By Eq.~\eqref{eq:outer}, the resulting test satisfies
\begin{equation}
 C'(p_R)+\ell_{(h,g)}(R,Y)<\varepsilon p_R(h,E).
\end{equation}
In Eq.~\eqref{eq:cancel} put $\kappa=st^d-A(t)\ne0$.
Division of $\ket R$ by $\kappa$ gives $\ket\chi+\kappa^{-1}\ket Y$ and scales both sides by $|\kappa|^{-2}$.
This proves Proposition~\ref{prop:reduce}.\hfill$\square$

\subsection{Proof of Lemma~\ref{lem:leading}}\label{app:weights}

We now choose the parameters in Eq.~\eqref{eq:contraction}.
First we choose $J$ and the weights to separate the degrees of the two components of $L(t)\ket Y$.
We then choose the coefficients $c_\alpha$ so that the required leading terms survive.
Throughout, the sets in $\mathcal S$ are proper subsets of $[m]$ and cover $[m]$.

\paragraph{Choosing the blocks and the degrees.}

It is convenient to start with positive rational weights satisfying $w(S)=\sum_{\alpha\in S}w_\alpha\le1$ for $S\in\mathcal S$.
Call a set \emph{tight} if its weight is one.
Starting with $w_\alpha=1/m$, choose an index that belongs to no tight set and increase its weight until a set containing it first becomes tight.
Since $\mathcal S$ covers $[m]$, this step is always possible and preserves all previous equalities.
Repeating it gives a family of tight sets covering $[m]$.

Let $\mathcal T_\alpha$ be the family of tight sets containing $\alpha$.
We choose $\alpha_0$ with $|\mathcal T_{\alpha_0}|$ minimal and retain the indices that belong to exactly the same tight sets,
\begin{equation}
 J=\{\alpha:\mathcal T_\alpha=\mathcal T_{\alpha_0}\}.
\end{equation}
Every tight set either contains $J$ or is disjoint from it.
Some tight set contains $J$ and is proper, so $\varnothing\ne J\subsetneq[m]$.
For $\alpha\notin J$, the family $\mathcal T_\alpha$ differs from $\mathcal T_{\alpha_0}$ and is at least as large.
It therefore contains a tight set that is disjoint from $J$.

To bound the degree of $\ket{N(t)}$, we need $w(S\setminus J)\le1-w(J)$ whenever $S$ meets $J$.
Suppose some $S$ violates this bound.
Choose $\gamma\in S\cap J$ and transfer a fraction $s$ of each weight in $J\setminus\{\gamma\}$ to $\gamma$.
All previous tight sets remain tight, since each contains either all of $J$ or none of it.
At $s=1$ the weight of $S$ would be $w(S\setminus J)+w(J)>1$.
We stop at the first value of $s$ at which a new set becomes tight.
This value is rational and lies strictly between zero and one, so the weights remain positive and all the constraints hold.
We then choose $J$ again using the enlarged family of tight sets.
Each transfer adds a tight set, so after finitely many transfers the bound holds.
Clearing denominators gives positive integer weights of maximum set weight $M$ and
\begin{equation}\label{eq:degree-bound}
 w(S\setminus J)\le d:=M-w(J)<M\qquad (S\cap J\ne\varnothing).
\end{equation}
Some set $S$ of weight $M$ contains $J$, so it attains the bound and $d\ge0$.
Every $\alpha\notin J$ belongs to a set of weight $M$ disjoint from $J$.

\paragraph{Avoiding cancellation.}

We now show that the degree bounds are attained simultaneously.
Write $\mu_S=(\bigotimes_{\alpha\in S}\bra{b_\alpha})\ket{\tau_S}\ne0$ for $S\in\mathcal S$ and $c_I=\prod_{\alpha\in I}c_\alpha$ for $I\subseteq J^c$, with $c_\varnothing=1$.
The degree of $A(t)$ is at most $M$, and Eq.~\eqref{eq:degree-bound} bounds that of $\ket{N(t)}$ by $d$.
Let $a$ and $\ket\eta$ be their respective coefficients at these degrees.
Since $\langle b_\alpha\vert\chi_\alpha\rangle=0$, the projection in Eq.~\eqref{eq:degrees} leaves the bra $\bra{b_J}=\bigotimes_{\alpha\in J}\bra{b_\alpha}$ unchanged.
It thus suffices to show $\langle b_J\vert\eta\rangle\ne0$.
We find
\begin{equation}\label{eq:leading-coefficients}
 a=\sum_{\substack{S\in\mathcal S,\ w(S)=M\\S\cap J=\varnothing}}
    c_S\mu_S,\qquad
 \langle b_J\vert\eta\rangle=
 \sum_{\substack{S\in\mathcal S,\ w(S)=M\\J\subseteq S}}
    c_{S\setminus J}\mu_S .
\end{equation}
To see this, note that a discarded block outside $S$ contributes the scalar one, whereas a retained block outside $S$ gives zero against $\bra{b_J}$.
For $J\subseteq S$ we have $w(S\setminus J)=d$ precisely when $w(S)=M$.
In both sums, attaining the indicated degree requires the highest power on every discarded block in $S$.

Within each sum the monomials are distinct and their coefficients are nonzero.
The set of weight $M$ containing $J$ gives a term in the second sum, and for each $\alpha\notin J$ the first sum has a term with $\alpha\in S$.
Hence $a$, $\langle b_J\vert\eta\rangle$ and each subsum $a_\alpha$ of the first sum over sets containing $\alpha$ are nonzero polynomials.
Each of these $|J^c|+2$ polynomials is affine in each variable, so their product is nonzero and has degree at most $|J^c|+2$ in each variable.
By the interpolation argument of Section~\ref{app:zeros}, we can choose every $c_\alpha$ from $\{1,\ldots,|J^c|+3\}$ so that this product is nonzero.
This proves Eq.~\eqref{eq:degrees} with all $a_\alpha\ne0$, including when $d=0$.

\section{A common event on a spanning tree}\label{app:tree}

In this appendix, we prove Proposition~\ref{prop:tree} by constructing a common event for the edges of a spanning tree.
We consider the case $\ket{Y_\perp}\ne0$, or equivalently $[m]\in\mathcal S$ in the expansion of Section~\ref{app:zeros}.
The product of the local zeros from Lemma~\ref{lem:zeros} then has nonzero amplitude on $\ket Y$.
We use this property to choose a single event $E$ of positive quantum probability and bound its probability separately for each cut using pairwise tests~\cite{Curchod2019,Zwerger2019}.
It is convenient to work with the unnormalized vector $\ket R=\ket Y+\kappa\ket\chi$ for $\kappa\ne0$ and rescale at the end.

\subsection{An inequality for each edge}

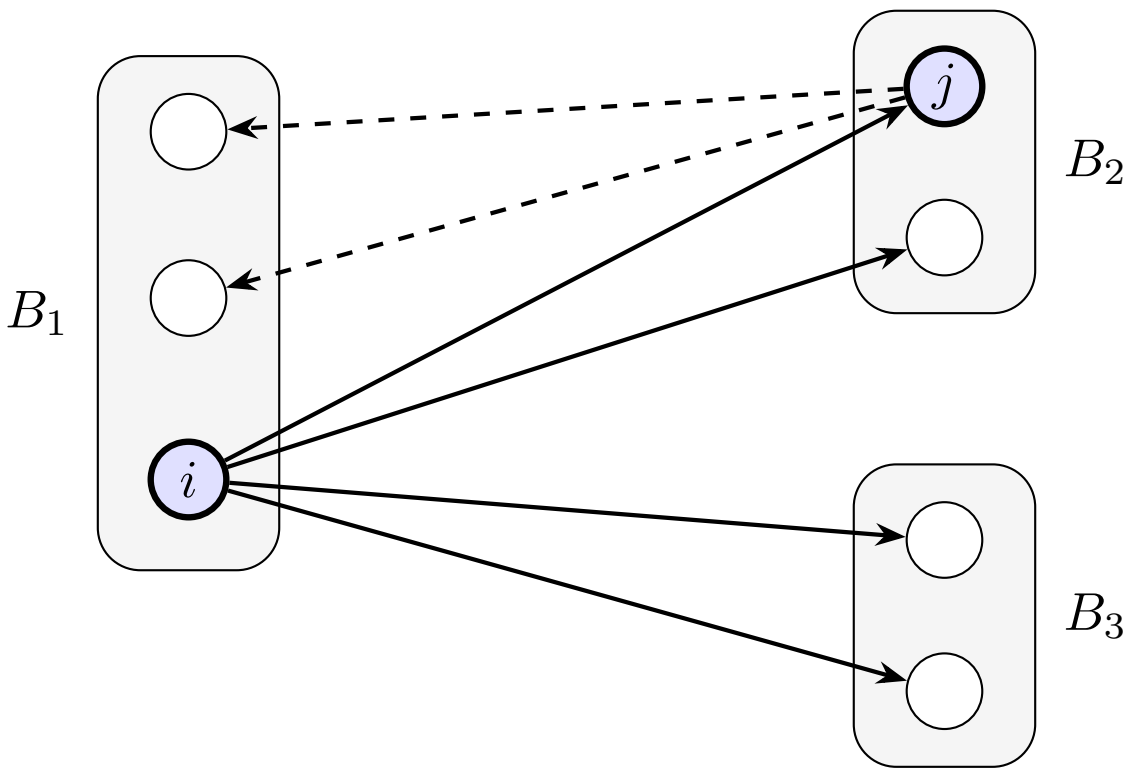
\begin{figure}[!ht]
\centering
\begin{tikzpicture}[
  site/.style={circle,draw,fill=white,inner sep=1.5pt,minimum size=5mm,font=\small},
  des/.style={circle,draw,very thick,fill=blue!12,inner sep=1.5pt,minimum size=5mm,font=\small},
  arr/.style={-{Stealth[length=2mm]},thick}]
\draw[rounded corners=8pt,fill=black!4] (-0.6,-1.2) rectangle (0.6,2.2);
\draw[rounded corners=8pt,fill=black!4] (4.4,0.5) rectangle (5.6,2.5);
\draw[rounded corners=8pt,fill=black!4] (4.4,-2.5) rectangle (5.6,-0.5);
\node[font=\small] at (-1.0,0.5) {$B_1$};
\node[font=\small] at (6.0,1.5) {$B_2$};
\node[font=\small] at (6.0,-1.5) {$B_3$};
\node[site] (k1) at (0,1.7) {};
\node[site] (k2) at (0,0.6) {};
\node[des] (i) at (0,-0.6) {$i$};
\node[des] (j) at (5,2.0) {$j$};
\node[site] (l1) at (5,1.0) {};
\node[site] (m1) at (5,-1.0) {};
\node[site] (m2) at (5,-2.0) {};
\draw[arr] (i)--(j);
\draw[arr] (i)--(l1);
\draw[arr] (i)--(m1);
\draw[arr] (i)--(m2);
\draw[arr,dashed] (j)--(k1);
\draw[arr,dashed] (j)--(k2);
\end{tikzpicture}
\caption{The spanning tree for three blocks.
Edges start at $i$ (solid) or at $j$ (dashed), and their endpoints lie in different blocks.
Every bipartition separates the endpoints of at least one edge.}
\label{fig:tree}
\end{figure}

We choose a spanning tree in which every edge starts at one of two sites.
Fix $i\in B_1$ and $j\in B_2$.
Join $i$ to every site outside $B_1$ and $j$ to every site in $B_1\setminus\{i\}$, and orient the edges away from $i$ as in Fig.~\ref{fig:tree}.
This choice ensures that the endpoints of each edge belong to different blocks.
Since the tree spans all sites, every cut separates the endpoints of some edge.

Fix an edge $e=(k,l)$.
For a complete event $E$, let $f_e$ denote its restriction to the sites outside $e$ and $E_{-k}$ its restriction to all sites except $k$.
We will choose $E$ with $p_R(E)>0$, so $\ket{R_{f_e}}\ne0$.
Let $\zeta_e$ be a leading outcome at $k$ of this conditional vector across $k\mid l$.

Let $P$ be a product of nonsignaling distributions across a cut separating $k$ and $l$.
Then $P|_{f_e}$ is a nonnegative multiple of a product on the pair.
We use Lemma~\ref{lem:chain}(b) on this pair, with a separate Schmidt setting for each edge.
Denoting the corresponding sum by $L_e$, we obtain
\begin{equation}\label{eq:edge}
 P(E)\le P(E_{-k})
 =P(E_{-k},\zeta_e)+P(E_{-k},\neg\zeta_e)
 \le P(E_{-k},\zeta_e)+L_e(P|_{f_e}).
\end{equation}

The equality uses nonsignaling, which allows us to change the setting at $k$ in the marginal $P(E_{-k})$.
Only the last inequality requires the cut to separate $k$ and $l$.
We denote the resulting bound by $C_e$ and write
\begin{equation}\label{eq:tree-sum}
 C_e(P)=P(E_{-k},\zeta_e)+L_e(P|_{f_e}),\qquad
 C(P)=C_0(P)+\sum_{e\in T} C_e(P).
\end{equation}
We still need a bound $P(E)\le C_0(P)+P(g)$ valid for all nonsignaling correlations.
Our task is to choose $E$, $g$, $C_0$ and $\kappa$ so that $C(p_R)+\ell_g(R,Y)$ is small compared with $p_R(E)$.

\subsection{Adapted coordinates}

We now choose local coordinates in which we can estimate the two terms in $C_e$ separately.
For $k\in B_\alpha$, take $\ket1_k=\ket{\beta_k}$ and contract $\ket{\chi_\alpha}$ with all the other bras of $\bra{b_\alpha}$.
By Lemma~\ref{lem:zeros}, the resulting vector is nonzero and orthogonal to $\ket1_k$.
Write it as $\gamma_k\ket0_k$ with $\gamma_k>0$ and $\ket0_k$ normalized, and complete these two directions to a basis.

The event $E$ will select $\ket1$ at every site except $i,j$ and one site in each further block.
For an edge $e=(k,l)$, all sites other than $k$ in its block therefore retain the outcome $\ket1$.
Since $l$ belongs to a different block, the conditional vector takes the form
\begin{equation}
 \ket{R_{f_e}}=\ket0_k\otimes\ket{w_e}_l+\ket{Y_{f_e}},
 \qquad \norm{\ket{Y_{f_e}}}\le\norm{\ket Y},
\end{equation}
where the first term is the contribution from $\kappa\ket\chi$.
Let $\rho_e$ be the unnormalized reduction of $\ket{R_{f_e}}$ at $k$, with eigenvalues $\lambda_{1,e}\ge\lambda_{2,e}\ge\cdots$, and put $\Pi_k=\id-\ket0_k\bra0_k$.
The largest Schmidt coefficient satisfies $\sqrt{\lambda_{1,e}}\ge\norm{\ket{w_e}}-\norm{\ket Y}$.
For the remaining coefficients and the leading direction we have
\begin{equation}\label{eq:tail}
 \max\left\{\sum_{r>1}\lambda_{r,e},\
       \lambda_{1,e}\norm{\Pi_k\ket{\zeta_e}}^2\right\}
 \le\operatorname{Tr}(\Pi_k\rho_e)
 =\norm{(\Pi_k\otimes\id)\ket{Y_{f_e}}}^2\le\norm{\ket Y}^2,
\end{equation}
where the two bounds on the left follow by evaluating the trace in two ways.
First, $\operatorname{Tr}(\Pi_k\rho_e)=\operatorname{Tr}\rho_e-\bra0\rho_e\ket0$ and $\bra0\rho_e\ket0\le\lambda_{1,e}$.
Second, expanding the trace in the eigenbasis of $\rho_e$ gives a sum of nonnegative terms, of which the leading term is $\lambda_{1,e}\norm{\Pi_k\ket{\zeta_e}}^2$.

Suppose we can make $\norm{\ket{w_e}}$ diverge on every edge.
Then Eq.~\eqref{eq:two-step} makes $L_e(p_{R_{f_e}})$ tend to zero, and Eq.~\eqref{eq:tail} forces the leading direction to approach $\ket0_k$ up to a phase.
To make $p_R(E_{-k},\zeta_e)$ small as well, it suffices to keep $\ket{R_{E_{-k}}}$ bounded while its component along $\ket0_k$ tends to zero.
By our choice of tree, we only need to arrange this for $k=i,j$.

\subsection{Choosing the two central measurements}\label{sec:tree}

We first solve the problem on the two central sites.
Contracting $\ket Y$ with the outcomes $\ket1$ at all sites outside $i,j$ gives $\ket H=\sum_{r,s}H_{sr}\ket r_i\ket s_j$.
By Eq.~\eqref{eq:zeros}, $H_{11}\ne0$.

We regard $H$ as a matrix from the space at $i$ to that at $j$.
We label an outcome at $i$ by a unit column $a$ if its ket is $\ket{\bar a}$, and an outcome at $j$ by $b$ if its ket is $\ket b$.
With this convention the joint amplitude is $b^\dagger Ha$.
The conditional vector at $j$ given $a$ is $Ha$, and the conditional vector at $i$ given $b$ is $\overline{H^\dagger b}$.
If the zeroth row of $H$ vanishes but its zeroth column does not, we interchange $i,j$ and their blocks before forming the tree.
This transposes $H$.

We seek measurements for a matrix $W$ obtained by adding a coefficient $K$ in the $\ket0_i\ket0_j$ direction.
In the next subsection we realize this contribution using $\kappa\ket\chi$.
Set
\begin{equation}
 W=H+Ke_0e_0^\dagger,\qquad \Lambda=|K|,\qquad \Pi=\id-e_0e_0^\dagger,\qquad
 v_j=\Pi He_1,\qquad v_i=\Pi H^\dagger e_1,
\end{equation}
where $e_r$ are coordinate vectors in the respective local bases.
For a unit column $u$ we write $\Pi_u=\id-uu^\dagger$.
The first part of the next lemma controls the two conditional vectors while keeping the joint amplitude nonzero.
The second part supplies the additional bound for arbitrary nonsignaling correlations.

\begin{lemma}[Two local measurements]\label{lem:pair}
Suppose $H_{11}\ne0$ and that $e_0^\dagger H=0$ implies $He_0=0$.
There are complex $K$ with $\Lambda\to\infty$ and, for each $K$, unit columns $a,b$ with $b_0\ne0$, an outcome $\tilde a$ at an additional setting at $i$, at most one additional setting at $j$, and a sum $L_0$ of probabilities on $\{i,j\}$ with the following properties.
As $\Lambda\to\infty$,
\begin{equation}\label{eq:pair-limits}
 Wa\to v_j,\qquad W^\dagger b\to v_i,\qquad b^\dagger Wa\to H_{11},
\end{equation}
with $v_i,v_j\ne0$ and errors $O(\Lambda^{-1})$ in the first two limits.
Moreover $H\tilde a\ne0$ and
\begin{equation}\label{eq:pair-test}
 Q(a,b)\le Q(\tilde a)+L_0(Q)\quad (Q\in\NS(\{i,j\})),\qquad
 L_0(p_W)+\frac{|(H\tilde a)^\dagger W\tilde a|^2}{\|H\tilde a\|^2}
 =O(\Lambda^{-1}),
\end{equation}
where $p_W$ refers to the unnormalized vector with coefficient matrix $W$.
\end{lemma}

We prove the lemma in Section~\ref{sec:pair}.
The idea is to vary $a,b$ slightly from $e_1$ towards $e_0$ to suppress the zeroth components of $Wa$ and $W^\dagger b$.
We then choose $\tilde a$ and $K$ to make the projection of $W\tilde a$ onto $H\tilde a$ small.

\subsection{Realization on the full system}

We now realize the two-site construction on the full system.
If we kept the outcome $\ket1$ throughout any block $B_\alpha$ with $\alpha\ge3$, the contraction of $\ket\chi$ would vanish.
For each fixed $K$ in Lemma~\ref{lem:pair}, we therefore replace $\ket1$ at one site $l$ of each such block by $(\ket1+\tau\ket0)/\sqrt{1+\tau^2}$ with $\tau>0$.
This gives a block amplitude $r_\alpha=\gamma_l\tau/\sqrt{1+\tau^2}$.
Let $f$ specify the resulting outcomes outside $i,j$ and set
\begin{equation}\label{eq:realize}
 \ket R=\ket Y+\frac{K}{\gamma_i\gamma_j\prod_{\alpha\ge3}r_\alpha}\ket\chi,
 \quad E=(f,a,b),\quad g=(f,\tilde a),\quad C_0(P)=L_0(P|_f),
\end{equation}
with the empty product equal to one.
Applying Eq.~\eqref{eq:pair-test} to $P|_f$ gives $P(E)\le C_0(P)+P(g)$.

Let $H'$ be the matrix of $\ket{Y_f}$.
The coefficient in Eq.~\eqref{eq:realize} compensates for the factors $r_\alpha$, so the matrix of $\ket{R_f}$ is exactly $W'=H'+Ke_0e_0^\dagger$.
For fixed $K$, we have $H'\to H$ and $W'\to W$ as $\tau\downarrow0$.

We choose $\tau$ separately for each $K$ before taking $\Lambda\to\infty$.
First require $0<\tau<1/\Lambda$, $H'\tilde a\ne0$ and $|r_\alpha|\le|b_0|$ for every $\alpha\ge3$.
By continuity we can also require that replacing $H,W$ by $H',W'$ changes each quantity on the left of Eq.~\eqref{eq:pair-limits} and the quantum sum in Eq.~\eqref{eq:pair-test} by less than $1/\Lambda$.
It follows that
\begin{equation}\label{eq:actual}
 p_R(E)\to|H_{11}|^2>0,\qquad
 C_0(p_R)+\ell_g(R,Y)=L_0(p_{W'})+
 \frac{|(H'\tilde a)^\dagger W'\tilde a|^2}{\|H'\tilde a\|^2}=O(\Lambda^{-1}).
\end{equation}

It remains to bound the contribution from the edges.
We first show that $\norm{\ket{w_e}}\ge c\Lambda$ on every edge for a constant $c>0$ independent of $\Lambda$.
For edges from $i$ to $B_2$ or from $j$ to $B_1$, every $r_\alpha$ cancels in Eq.~\eqref{eq:realize}.
The contraction of the block of the second endpoint tends to $\gamma_l\ket0_l$ up to a phase, so $\norm{\ket{w_e}}$ grows linearly in $\Lambda$.

For an edge from $i$ to $B_\alpha$ with $\alpha\ge3$, the factor $r_\alpha$ is missing.
Instead, $B_2$ contributes $\gamma_j\overline{b_0}$ and the contraction on $B_\alpha$ with $l$ left out has a nonzero limit.
Our choice of $\tau$ thus gives $\norm{\ket{w_e}}\ge c\Lambda|b_0|/|r_\alpha|\ge c\Lambda$ for some $c>0$.

By Eqs.~\eqref{eq:two-step} and~\eqref{eq:tail}, both $L_e(p_{R_{f_e}})$ and $\norm{\Pi_k\ket{\zeta_e}}$ are $O(\Lambda^{-1})$.
The conditional vectors at $i$ and $j$ given $E_{-i}$ and $E_{-j}$ are $\overline{W'^\dagger b}$ and $W'a$, which are bounded with $e_0$ components $O(\Lambda^{-1})$ by Eq.~\eqref{eq:pair-limits}.
Hence
\begin{equation}
 p_R(E_{-k},\zeta_e)^{1/2}
 \le |\langle 0\vert R_{E_{-k}}\rangle|
     +\|\Pi_k\ket{\zeta_e}\|\,\|\ket{R_{E_{-k}}}\|=O(\Lambda^{-1}),
\end{equation}
and Eqs.~\eqref{eq:tree-sum} and~\eqref{eq:actual} give
\begin{equation}
 \frac{C(p_R)+\ell_g(R,Y)}{p_R(E)}=O(\Lambda^{-1})\longrightarrow0.
\end{equation}

Choose a finite $\Lambda$ for which this ratio is below $\varepsilon$.
The vector $\ket{Y_g}$ is nonzero because $H'\tilde a\ne0$.
With $\kappa$ the coefficient of $\ket\chi$ in Eq.~\eqref{eq:realize}, the same ratio holds for $\ket X=\kappa^{-1}\ket R=\ket\chi+\kappa^{-1}\ket Y$.
Equations~\eqref{eq:edge} and~\eqref{eq:pair-test} give the required classical bounds.
This proves Proposition~\ref{prop:tree}.\hfill$\square$

\subsection{Proof of Lemma~\ref{lem:pair}}\label{sec:pair}

We first choose $a,b$ to suppress the zeroth components of $Wa$ and $W^\dagger b$ while keeping $b^\dagger Wa$ nonzero.
We take the unit vectors obtained by positive normalization of the columns
\begin{equation}\label{eq:ab}
 a\ \propto\ e_1+\frac{-H_{01}+\Lambda^{-1}}{K}e_0,\qquad
 b\ \propto\ e_1+\frac{-\overline{H_{10}}+\Lambda^{-1}}{\bar K}e_0 .
\end{equation}
Acting on the first unnormalized column with $Ke_0e_0^\dagger$ gives $(-H_{01}+\Lambda^{-1})e_0$.
This cancels the zeroth component of $He_1$ up to $\Lambda^{-1}$, and the same argument applies to $W^\dagger$ and $b$.
The correction $\Lambda^{-1}$ ensures $b_0\ne0$ for all sufficiently large $\Lambda$, even if $H_{10}=0$.
This gives Eq.~\eqref{eq:pair-limits} with errors $O(\Lambda^{-1})$.
The components of $v_i$ and $v_j$ along $e_1$ are $\overline{H_{11}}$ and $H_{11}$, respectively, so both vectors are nonzero.

We next choose an outcome $\tilde a$ at a new setting at $i$ to obtain Eq.~\eqref{eq:pair-test}.
We need both the sum $L_0(p_W)$ and the projection of $W\tilde a$ onto $H\tilde a$ to be small.
The choice depends on the zeroth row of $H$.
As above, $\propto$ denotes positive normalization.

\emph{Case $e_0^\dagger H\ne0$.}
Nonsignaling gives $Q(a,b)\le Q(b)\le Q(\tilde a)+Q(\neg\tilde a,b)$.
Taking $L_0(Q)=Q(\neg\tilde a,b)$ gives $L_0(p_W)=\|\Pi_{\tilde a}W^\dagger b\|^2$.
In view of Eq.~\eqref{eq:pair-limits}, we let $\tilde a$ approach the direction of $v_i$ and use the freedom in $K$ to make $H\tilde a$ and $W\tilde a$ orthogonal.
Choose $u$ with $u_0=1$ and $e_0^\dagger Hu\ne0$, which is possible since the zeroth row is nonzero.
For real $t\downarrow0$ we take
\begin{equation}
 z=v_i+tu,\qquad \tilde a=\frac{z}{\|z\|},\qquad
 K=-\frac{\norm{Hz}^2}{t(Hz)^\dagger e_0}.
\end{equation}
Since $z_0=t$, this $K$ solves $(Hz)^\dagger Wz=\|Hz\|^2+Kt(Hz)^\dagger e_0=0$.
The affine function $(Hz)^\dagger e_0$ of $t$ has nonzero slope, so it is nonzero for all sufficiently small $t>0$.
Also $e_1^\dagger Hv_i=\|v_i\|^2>0$, hence $H\tilde a\ne0$ and $\Lambda\to\infty$.
Since $\Lambda=O(t^{-2})$ and $\|\Pi_{\tilde a}W^\dagger b\|=O(t+\Lambda^{-1})$, the quantum expression in Eq.~\eqref{eq:pair-test} is $O(\Lambda^{-1})$.

\emph{Case $e_0^\dagger H=0$.}
By assumption $He_0=0$ as well.
The quotient in Eq.~\eqref{eq:pair-test} is then $\|H\tilde a\|^2$, so we want $\tilde a$ to approach $e_0$ while $H\tilde a\ne0$.
We introduce another setting at $j$ and, for real $K\to+\infty$, choose
\begin{equation}
 \tilde b\ \propto\ v_j+K^{-1/2}e_0,\qquad
 \tilde a\ \propto\ W^\dagger\tilde b\ \propto\
 H^\dagger v_j+\sqrt K e_0 .
\end{equation}
Applying nonsignaling twice gives $Q(a,b)\le Q(a)\le Q(a,\neg\tilde b)+Q(\tilde b)$ and $Q(\tilde b)\le Q(\tilde a)+Q(\neg\tilde a,\tilde b)$.
We may therefore take $L_0(Q)=Q(a,\neg\tilde b)+Q(\neg\tilde a,\tilde b)$.
On $\ket W$, the first term is $\|\Pi_{\tilde b}Wa\|^2=O(K^{-1})$ by Eq.~\eqref{eq:pair-limits}.
The second vanishes by the choice of $\tilde a$.
Finally $e_1^\dagger H^\dagger v_j=\|v_j\|^2>0$, so $H^\dagger v_j\ne0$ and hence $HH^\dagger v_j\ne0$.
Thus $H\tilde a\ne0$ for every finite $K>0$ with $\|H\tilde a\|=O(K^{-1/2})$, and the quantum expression in Eq.~\eqref{eq:pair-test} is again $O(\Lambda^{-1})$.

In both cases we complete each selected vector to a local orthonormal basis, using the same setting wherever that outcome occurs.

\section{Conditional Bell pairs and chained measurements}\label{app:localize}

In this appendix, we show how to prepare the Bell pairs and choose the chained measurements in Lemma~\ref{lem:localize}.
We first fix $A_j$ as Bob's partner and show that Bob's reduced state is maximally mixed for every conditioning outcome of positive probability.

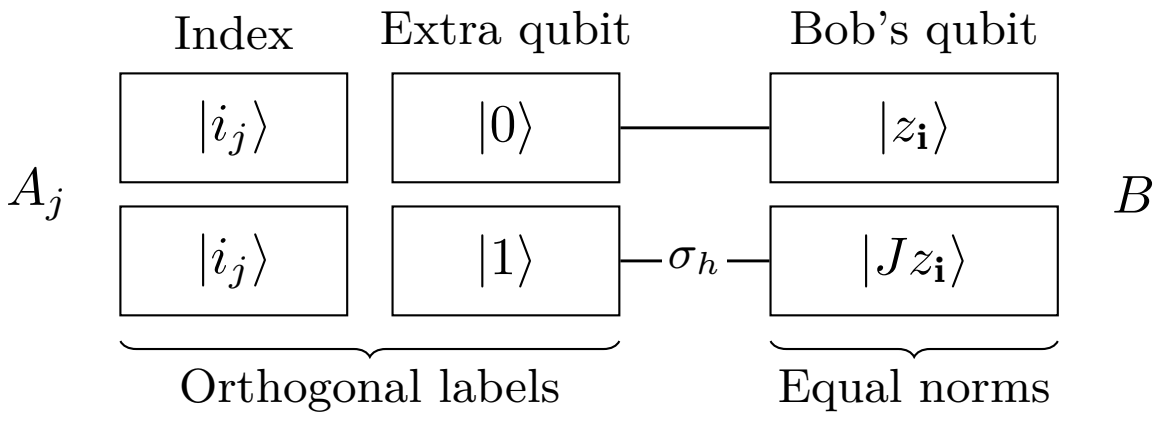
\begin{figure}[!ht]
\centering
\begin{tikzpicture}[
  font=\small,
  register/.style={draw=black,minimum width=15mm,minimum height=7.2mm,
                   inner sep=1.5pt,align=center},
  wire/.style={line width=.55pt},
  svlabel/.style={font=\footnotesize,inner sep=1pt},
  party/.style={font=\small\bfseries,inner sep=1.5pt}]
\node[party] at (-1.05,0) {$A_j$};
\node[party] at (6.20,0) {$B$};
\node[svlabel] at (0.25,1.07) {Index};
\node[svlabel] at (2.05,1.07) {Extra qubit};
\node[svlabel] at (4.75,1.07) {Bob's qubit};
\node[register] (r0) at (.25,.44) {$\ket{i_j}$};
\node[register] (r1) at (.25,-.44) {$\ket{i_j}$};
\node[register] (f0) at (2.05,.44) {$\ket0$};
\node[register] (f1) at (2.05,-.44) {$\ket1$};
\node[register,minimum width=19mm] (z0) at (4.75,.44) {$\ket{z_{\mathbf i}}$};
\node[register,minimum width=19mm] (z1) at (4.75,-.44) {$\ket{Jz_{\mathbf i}}$};
\draw[wire] (f0)--(z0);
\draw[wire] (f1)--node[svlabel,fill=white] {$\sigma_h$} (z1);
\draw[decorate,decoration={brace,amplitude=3pt,mirror}] (-.5,-.97)--(2.8,-.97)
 node[midway,below=4pt,svlabel] {Orthogonal labels};
\draw[decorate,decoration={brace,amplitude=3pt,mirror}] (3.8,-.97)--(5.7,-.97)
 node[midway,below=4pt,svlabel] {Equal norms};
\end{tikzpicture}
\caption{For each fixed $i_j$, the two rows are the two terms in Eq.~\eqref{eq:sv-conditional}.
The outcome signs affect only the relative phase.
Bob's two vectors are orthogonal and have equal norms.}
\label{fig:psiz}
\end{figure}

\medskip
\noindent\textbf{The conditional state.}
For every $k\ne j$, let $A_k$ measure its index register in the basis $\{\ket r:1\le r\le d\}$ and its extra qubit in the basis $\ket\pm=(\ket0\pm\ket1)/\sqrt2$.
The choice of basis at each measured site is independent of $j$ and $\ket Z$.
Measuring in the sign basis preserves both terms of Eq.~\eqref{eq:partners}, while the extra qubit at $A_j$ keeps them orthogonal (Fig.~\ref{fig:psiz}).
Let $h$ denote the outcomes of these measurements and $\sigma_h$ the product of the signs.
The outcomes fix all indices except $i_j$, leaving the unnormalized conditional vector
\begin{equation}\label{eq:sv-conditional}
 \ket{(\Psi_Z)_h}
 =2^{-m/2}\sum_{i_j=1}^d\ket{i_j}
   \left(\ket0\ket{z_{\mathbf i}}+\sigma_h\ket1\ket{Jz_{\mathbf i}}\right).
\end{equation}

The point of using the spin flip is that, for each $i_j$, the two vectors on Bob's qubit contribute equally to his reduced state in orthogonal directions.
Indeed, orthogonality and equality of norms give $\ket z\bra z+\ket{Jz}\bra{Jz}=\|z\|^2\id_2$ for every qubit column $z$, including $z=0$.
Tracing out the index register and the extra qubit at $A_j$ therefore gives
\begin{equation}\label{eq:sv-marginal}
 \operatorname{Tr}_{A_j}
 \left(\ket{(\Psi_Z)_h}\bra{(\Psi_Z)_h}\right)
 =2^{-m}\sum_{i_j=1}^d \|z_{\mathbf i}\|^2\id_2
 =\frac{p_{\Psi_Z}(h)}{2}\id_2 .
\end{equation}
Whenever $p_{\Psi_Z}(h)>0$, Bob's normalized state is $\id_2/2$.
The conditional pure state thus has two equal Schmidt coefficients.

\medskip
\noindent\textbf{The chained measurements.}
Fix $(j,h)$ with $p_{\Psi_Z}(h)>0$.
In Schmidt bases the normalized conditional state is $\ket{\Phi^+}=(\ket{00}+\ket{11})/\sqrt2$ on the two Schmidt supports.
Our goal is to make the outcomes at consecutive positions agree with high probability and the outcomes at the endpoints disagree with the same probability.
We divide a semicircle into $2M$ equal arcs and, for $r=0,\ldots,2M-1$, take the coplanar Bloch directions
\begin{equation}\label{eq:sv-directions}
 \mathbf u_r=(\sin\theta_r,0,\cos\theta_r),\qquad
 \theta_r=\frac{r\pi}{2M}.
\end{equation}
At even positions $A_j$ uses the binary projectors $\Pi_\pm(\mathbf u_r)=(\id_2\pm\mathbf u_r\cdot\boldsymbol\sigma)/2$.
At odd positions Bob uses their transposes in his Schmidt basis.
For any two qubit operators $R,S$ we have $\bra{\Phi^+}R\otimes S^{\mathsf T}\ket{\Phi^+}=\operatorname{Tr}(RS)/2$.
Consequently, for two directions at angle $\theta$,
\begin{equation}\label{eq:sv-chain-prob}
 \Pr(\text{unequal}\mid h)=\frac{1-\cos\theta}{2}
 =\sin^2(\theta/2),\qquad
 \Pr(\text{equal}\mid h)=\cos^2(\theta/2).
\end{equation}
Consecutive directions differ by $\pi/(2M)$, whereas the endpoints differ by $\pi-\pi/(2M)$.
Substituting these angles in Eq.~\eqref{eq:sv-chain-prob} gives the same loss probability $\sin^2(\pi/(4M))$ for all $2M$ comparisons.

It remains to specify a finite family of rank-one measurements on the full local spaces.
We extend each binary measurement by assigning the orthogonal complement of the Schmidt support to one outcome.
We then refine the projectors into rank-one projectors and group the outcomes only when evaluating the chain.
For $p_{\Psi_Z}(h)=0$, we may choose arbitrary local bases and binary groupings.
We include a separate set of settings for every $(j,h)$ in advance.
Thus neither $A_j$ nor Bob needs to know the other parties' outcomes when choosing a measurement.
This proves Lemma~\ref{lem:localize}.\hfill$\square$

\section{A local model for a qubit and a group of parties}\label{app:local}

In this appendix, we construct the Bell local model of Lemma~\ref{lem:sphere} for ensembles that share a common mean and are close to the uniform measure on the Bloch sphere.
We seek a convex combination of products $A^x(a)B^y(b)$ that reproduces Eq.~\eqref{eq:sphere}, with weights independent of both settings.

As a first approximation, let Alice and Bob use shared randomness to select a small cell on the sphere according to its uniform measure.
Alice samples one of her outcomes in that cell, while Bob responds to a representative direction.
To recover the exact probabilities, we must correct both the probability of selecting the cell and the direction used by Bob.
The difficulty in correcting these errors is that the factor $K(\mathbf{u},\mathbf{v})=1-\mathbf{u}\cdot\mathbf{v}$ in Eq.~\eqref{eq:sphere} vanishes when $\mathbf{u}=\mathbf{v}$.
Even a small subtraction can then make a probability negative.
We will expand $K$ into nonnegative products and carry out the subtractions needed for normalization only in regions where $K$ is bounded away from zero.

\subsection{Grouping nearby outcomes}

We write $\mathbf{u}=\mathbf{u}_a^x$ and $\mathbf{v}=\mathbf{v}_b^y$, and use Euclidean distances on the unit sphere.
The weights $\nu^y(b)$ form a probability distribution on Bob's outcome labels with $\sum_b\nu^y(b)\mathbf{v}_b^y=0$.
When restricting a distribution to a region $G\subseteq\mathbb S^2$, we retain all labels $b$ with $\mathbf{v}_b^y\in G$, including distinct labels with the same direction.

Fix $0<\eta\le10^{-12}$.
Let $\mathbf{r}_1,\ldots,\mathbf{r}_4$ be the vertices of an inscribed regular tetrahedron.
We partition the sphere into finitely many cells $C_s$ of diameter at most $\eta$.
We require each cap $H_j$ of radius $1/40$ about $\mathbf{r}_j$ to be a union of cells.
The cells can be chosen with positive uniform measures $p_s=\omega(C_s)$ and boundaries of measure zero, for example by subdividing the caps and their complement separately.
We require that for every setting $x$ and every cell $C_s$,
\begin{equation}\label{eq:cell}
 \mu_x(C_s)=p_s d_s^x,\qquad |d_s^x-1|\le\eta .
\end{equation}
For a fixed partition these conditions hold in a weak neighborhood of $\omega$, by the continuity-set criterion for weak convergence~\cite{Billingsley1999}.
Let $A_s^x$ be Alice's conditional law given $\mathbf{u}\in C_s$.
In terms of these laws, Eq.~\eqref{eq:sphere} reads
\begin{equation}\label{eq:cell-law}
 p(a,b\mid x,y)=\sum_s p_s A_s^x(a)\nu^y(b)d_s^x K(\mathbf{u},\mathbf{v}).
\end{equation}
For the approximate model, the parties draw $s$ with probability $p_s$.
Alice then samples from $A_s^x$, and Bob uses a fixed representative $\mathbf{u}_s\in C_s$ to sample from $\nu^y K(\mathbf{u}_s,\cdot)$.
The latter is a probability distribution since Bob's directions have zero mean under $\nu^y$.
Thus the approximation amounts to replacing $d_s^x$ by one and $\mathbf{u}$ by $\mathbf{u}_s$ in Eq.~\eqref{eq:cell-law}.

The four caps allow us to correct this approximation.
For each cell we will find two caps and a region of Bob's sphere on which $K$ has a positive lower bound for all of Alice's directions in the cell or either cap.
We also need Bob to assign this region a probability bounded away from zero for every setting $y$.

We use $i$ to denote either a cell label $s$ or a cap $H_j$.
For each cap we define
\begin{equation}
 P_j=\omega(H_j)=\frac{(1/40)^2}{4}=\frac1{6400},\qquad
 A_{H_j}^x=\sum_{s:\,C_s\subseteq H_j}\frac{p_s}{P_j}\, A_s^x .
\end{equation}
The weights in this mixture are independent of $x$, so a subtraction involving $A_{H_j}^x$ can later be distributed among the cells of $H_j$ with fixed coefficients.
We take $\mathbf{z}_{H_j}=\mathbf{r}_j$ and $\mathbf{z}_s=\mathbf{r}_j$ for $C_s\subseteq H_j$, and put $\mathbf{z}_s=\mathbf{u}_s$ for the remaining cells.
For either type of index, set
\begin{equation}
 G_i=\{\mathbf{v}\in \mathbb S^2:\|\mathbf{v}-\mathbf{z}_i\|\ge 1/10\}.
\end{equation}
On the support of $A_i^x$ we have $\|\mathbf{u}-\mathbf{z}_i\|\le1/40$.
Hence for $\mathbf{v}\in G_i$ the kernel satisfies $K(\mathbf{u},\mathbf{v})=\|\mathbf{u}-\mathbf{v}\|^2/2\ge(3/40)^2/2$.

For each $s$ we can choose two distinct caps $h,k$ such that $G_h\cup G_k=\mathbb S^2$ and
\begin{equation}\label{eq:common-region}
 \nu^y(G_s\cap G_h\cap G_k)\ge 1/6
 \qquad\text{for all }y.
\end{equation}
To see this, choose a face of the tetrahedron with outward unit normal $\mathbf{n}$ such that $\mathbf{n}\cdot\mathbf{z}_s\ge1/3$.
Such a face exists because the tetrahedron $\{\mathbf v:\mathbf n_k\cdot\mathbf v\le1/3\ \forall k\}$, with $\mathbf n_k=-\mathbf r_k$, meets the unit sphere only at its vertices.
Choose $h,k$ centered at any two vertices of this face.
The balls of radius $1/10$ about the two vertices are disjoint, so $G_h\cup G_k=\mathbb S^2$.
Both vertices have scalar product $1/3$ with $\mathbf{n}$.
Hence all three excluded balls lie in the half-space $\mathbf{n}\cdot\mathbf{v}>1/5$.
If this half-space has $\nu^y$-probability $p$, the zero mean gives $0\ge p/5-(1-p)$, so $p\le5/6$.
This proves Eq.~\eqref{eq:common-region}.
The same bound holds for any three distinct caps, since any three vertices form a face.

We write $D^y$ for $\nu^y$ conditioned on the common region, leaving the indices implicit.
Equation~\eqref{eq:common-region} gives the pointwise bound $D^y\le6\nu^y$.

\subsection{A nonnegative product expansion}

We now correct the cell probabilities and directions in Eq.~\eqref{eq:cell-law}.
For each cell $s$, we separate a term $c_s$ that Bob can evaluate alone and express the remainder as a sum of nonnegative products.
For $\mathbf{u}\in C_s$ we seek a finite expansion
\begin{equation}\label{eq:separable-kernel}
 d_s^x K(\mathbf{u},\mathbf{v})=c_s(\mathbf{v})+\sum_j\lambda_{sj} f_{sj}(x,a)g_{sj}(\mathbf{v}),
 \qquad
 \lambda_{sj}\ge0,\quad \sum_j\lambda_{sj}=O(\eta),
\end{equation}
where $c_s\ge0$, both factors in each product take values in $[0,1]$, and $|c_s(\mathbf{v})-K(\mathbf{u}_s,\mathbf{v})|=O(\eta)$.
Here and below the constants are independent of the partition and of the Bell scenario.

The identity $K(\mathbf{u},\mathbf{v})=\|\mathbf{u}-\mathbf{v}\|^2/2$ allows us to treat the three coordinates separately.
Let $w,w'$ be corresponding coordinates of $\mathbf{u},\mathbf{v}$.
All values of $w$ in the cell lie in an interval $[l,r]\subset[-1,1]$ of length at most $\eta$.
The squared distance from $w'$ to this interval depends only on Bob's coordinate.
We express the remainder as an integral of nonnegative products over the short interval.
Writing $t_+=\max\{t,0\}$, we have
\begin{align*}
 \tfrac12(w-w')^2
 ={}&\tfrac12(l-w')_+^2+\tfrac12(w'-r)_+^2\\
 &+\int_l^r\!\left[
 \mathbf 1_{\{w>t\}}(t-w')_+
 +\mathbf 1_{\{w<t\}}(w'-t)_+\right]\,\mathrm dt .
\end{align*}
To verify the identity, integrate $(t-w')_+$ from $l$ to $w$ and $(w'-t)_+$ from $w$ to $r$.

To obtain a finite sum, we split the interval at all the values of $w$ occurring in the cell over Alice's finitely many settings and outcomes.
On each open subinterval the indicators are constant.
Each of the two integrals over a subinterval therefore factors into an indicator on Alice's side and a function of $w'$ bounded by twice the subinterval length.
Scaling the latter to $[0,1]$ gives a finite sum of products with total coefficient at most $4\eta$ per coordinate.

Let $c_s(\mathbf{v})$ be $1-\eta$ times the sum, over all three coordinates, of the two terms outside the integral.
This sum is bounded by $K(\mathbf{u}_s,\mathbf{v})\le2$.
The remaining multiplier $d_s^x-(1-\eta)$ lies between zero and $2\eta$, so this part contributes at most $4\eta$ to the sum of coefficients.
For the integral terms, absorbing $d_s^x/(1+\eta)$ into Alice's factors multiplies the coefficient bound by $1+\eta$.
Thus we can take
\begin{equation}
 \sum_j\lambda_{sj}\le4\eta+12\eta(1+\eta)\le17\eta,\qquad
 0\le K(\mathbf{u}_s,\mathbf{v})-c_s(\mathbf{v})\le 12\eta+2\eta=14\eta .
\end{equation}

We next normalize the factors in Eq.~\eqref{eq:separable-kernel}, starting with Bob's responses.
For cell $s$, choose $h,k$ as in Eq.~\eqref{eq:common-region} and condition $\nu^y$ on $G_s\cap G_h\cap G_k$ to obtain $D^y$.
Using the same $D^y$ throughout the cell will let us cancel all added probabilities in a single term.

To control the support of the corrections, we use $G_h\cup G_k=\mathbb S^2$.
We split each $g_{sj}$ into its restrictions to $G_h$ and $G_h^c\subseteq G_k$.
This at most doubles $\sum_j\lambda_{sj}$.
After relabeling, each $g_{sj}$ is supported on $G_{i(j)}$ for some $i(j)\in\{h,k\}$.

For $g=c_s$ or $g=g_{sj}$, we set
\begin{equation}
 B[g]^y(b)=\nu^y(b)g(\mathbf{v}_b^y)+\bigl(1-\langle g\rangle_{\nu^y}\bigr)D^y(b),
 \qquad
 \langle g\rangle_{\nu^y}=\sum_b\nu^y(b)g(\mathbf{v}_b^y).
\end{equation}
Since $g_{sj}\le1$ and $c_s\le K(\mathbf{u}_s,\cdot)$, both have $\nu^y$-mean at most one.
Thus $B_{s0}=B[c_s]$ and $B_{sj}=B[g_{sj}]$ are probability distributions satisfying
\begin{equation}\label{eq:domination}
 B_{s0}^y\ge 10^{-3}\nu^y\ \text{on }G_s,\qquad
 B_{sj}^y\le7\nu^y,\quad
 \operatorname{supp} B_{sj}^y\subseteq G_{i(j)} .
\end{equation}
Indeed, on $G_s$ we have $c_s\ge(3/40)^2/2-14\eta$, and $D^y\le6\nu^y$ bounds the density added in each completion.

For brevity, we write $AB$ for the product $A^x(a)B^y(b)$ and suppress settings when the dependence is clear.
Substituting the completed responses in Eq.~\eqref{eq:separable-kernel} and using $\langle K(\mathbf{u},\cdot)\rangle_{\nu^y}=1$, we obtain
\begin{equation}\label{eq:normalized-kernel}
 A_s\nu\,d_s^xK
 = A_s B_{s0}+\sum_j\lambda_{sj}(A_s f_{sj})B_{sj}
 + A_s\Bigl(d_s^x-1-\sum_j\lambda_{sj}f_{sj}\Bigr)D .
\end{equation}
For fixed $x,a$, the total mass added to Bob's factors is $1+\sum_j\lambda_{sj}f_{sj}-d_s^x$.
The last term cancels precisely this mass because every completion uses $D$.

On Alice's side we use the cap $i(j)$ associated with the support of $B_{sj}$.
We replace $A_s f_{sj}$ by the probability distribution
\begin{equation}
 A_s f_{sj}+\bigl(1-\langle f_{sj}\rangle_{A_s}\bigr)A_{i(j)}
\end{equation}
and subtract the added term separately.
Here $\langle f_{sj}\rangle_{A_s}=\sum_a A_s^x(a)f_{sj}(x,a)$ may depend on $x$.
Each normalized product now contributes to a local mixture with weight $p_s\lambda_{sj}$.
We are left with the last term in Eq.~\eqref{eq:normalized-kernel} and the terms subtracted when completing Alice's responses.
We next show how to incorporate both into a local mixture.

\subsection{Absorbing the signed terms into a local mixture}

The mass of an individual correction may depend on Alice's setting.
Multiplying Eq.~\eqref{eq:normalized-kernel} by $p_s$ and summing over $s$ gives the reference sum $\sum_s p_s A_s B_{s0}$ alongside the normalized products and the corrections.
To recover fixed mixing weights, we combine each correction with part of this reference sum.
We take products $tA_i B$ from this sum, with $t\ge0$ independent of both settings and $B^y$ supported on $G_i$.
We will check at the end that the lower bound in Eq.~\eqref{eq:domination} suffices for all these subtractions.

Each initial correction has the form
\begin{equation}\label{eq:signed-term}
 U^x B^y,\qquad |U^x|\le t A_i^x,\qquad B^y\le7\nu^y,\qquad
 \operatorname{supp}B^y\subseteq G_i .
\end{equation}
For the last term of Eq.~\eqref{eq:normalized-kernel} we have $i=s$, $B=D$ and $t=35\eta p_s$, since splitting the functions $g_{sj}$ gives $\sum_j\lambda_{sj}\le34\eta$.
For the terms subtracted when completing Alice's laws, $i$ is a cap index and $U$ is a scalar multiple of $A_i$ at each setting.
The sum of the bounds $t$ over these terms is at most $\sum_{s,j}p_s\lambda_{sj}\le34\eta$.

We first transfer the corrections from individual cells to the four caps.
Let $r(x)=\sum_a U^x(a)$ be the signed mass of a correction, so $|r(x)|\le t$.
Whenever $B$ is supported on $G_i\cap G_h$, we can replace $U$ by $r(x)A_h$ at the expense of two terms from the reference sum.
Indeed,
\begin{equation}\label{eq:move}
 t(A_i+A_h)B+UB
 =\bigl[t(A_i+A_h)+U-r(x)A_h\bigr]B+r(x)A_hB .
\end{equation}
The two contributions $tA_i+U$ and $(t-r(x))A_h$ in the bracket are nonnegative and have combined mass $2t$.
After normalization the first term is therefore a local product with weight $2t$, and we can omit terms with $t=0$.
The remaining correction $r(x)A_hB$ has the same marginal $r(x)B$ on Bob's side as $UB$.

For a cell $s$, the correction uses $B=D$ supported on $G_s\cap G_h\cap G_k$, so Eq.~\eqref{eq:move} applies with $i=s$.
All remaining signed terms now use the four cap distributions, and the sum of their bounds $t$ is at most $(35+34)\eta=69\eta$.

We next reduce the four caps to two.
With only two caps, any dependence on $x$ in their contributions to Bob's marginal must cancel between them.
This will allow us to use the common mean assumption in Lemma~\ref{lem:sphere}.

Take $i\in\{H_3,H_4\}$ and let $h=H_1$, $k=H_2$.
The support of $B$ lies in $G_i$ but may extend beyond each of $G_h$ and $G_k$.
Since $G_h\cup G_k=\mathbb S^2$, we can split $B$ into its restrictions $B_1,B_2$ to $G_h,G_h^c$, respectively.
Their masses $b_1(y),b_2(y)$ may depend on $y$, so we cannot use them as mixing weights.
Instead, we take $D$ to be $\nu$ conditioned on $G_i\cap G_h\cap G_k$ and write
\begin{equation}\label{eq:split-law}
 B=(B_1+b_2D)+(B_2+b_1D)-D .
\end{equation}
Both terms in parentheses are probability distributions, and the three coefficients $1,1,-1$ are independent of $y$.
The first and last distributions are supported on $G_i\cap G_h$, and the second on $G_i\cap G_k$.
We apply Eq.~\eqref{eq:move} to each, reversing the sign of $U$ for the last term.
The sum of the bounds $t$ increases by at most a factor of three.
Each distribution is now bounded by $7\nu^y+6\nu^y=13\nu^y$.
The normalization in Eq.~\eqref{eq:move} uses only the bound on $U$ and the unit mass of $B$, so it applies unchanged.

We can now use the fact that all of Alice's ensembles have the same mean.
By Eq.~\eqref{eq:sphere}, Bob's marginal is then independent of $x$.
Every local product already obtained and every product taken from the reference sum also has this property.
It follows that the remaining signed sum has a marginal on Bob's side independent of $x$.
Writing this sum as
\begin{equation}
 A_{H_1}^x R_1^{xy}+A_{H_2}^x R_2^{xy},\qquad
 R_i^{xy}=\sum_l a_{il}(x)B_{il}^y,\qquad
 \sum_{i,l}\|a_{il}\|_\infty\le207\eta ,
\end{equation}
we conclude that $R_1^{xy}+R_2^{xy}$ is independent of $x$.
Thus any change in $R_1$ as $x$ varies is exactly compensated by the opposite change in $R_2$.
To isolate this dependence, fix a setting $x_0$ and put
\begin{equation}
 \Delta^{xy}=R_1^{xy}-R_1^{x_0y}=R_2^{x_0y}-R_2^{xy}.
\end{equation}
In $A_{H_i}^x R_i^{x_0y}$ the coefficients $a_{il}(x_0)$ are constants.
We keep the products with positive coefficients in the local mixture and subtract those with negative coefficients from the reference sum using their absolute weights.
It remains to treat $(A_{H_1}-A_{H_2})\Delta$.
The two expressions for $\Delta$ show that it is supported on $G_{H_1}\cap G_{H_2}$.

To apply the lower bound in Eq.~\eqref{eq:domination} at both caps, we need each distribution in the expansion of $\Delta$ to have this same support restriction.
We enforce it by applying a linear map to the first expression for $\Delta$, replacing each $B_{1l}^y$ by
\begin{equation}
 B_{1l}^y|_{G_{H_2}}+B_{1l}^y(G_{H_2}^c)D^y ,
\end{equation}
where $D^y$ is $\nu^y$ conditioned on $G_{H_1}\cap G_{H_2}$.
This map moves all mass outside $G_{H_2}$ to $D^y$.
It fixes $\Delta$, which vanishes there, and sends each $B_{1l}^y$ to a probability distribution on the intersection.
For each resulting term $\alpha(x)(A_{H_1}-A_{H_2})B$ we set $t=\|\alpha\|_\infty$.
Adding $t(A_{H_1}+A_{H_2})B$ gives the nonnegative product
\begin{equation}
 \bigl[(t+\alpha(x))A_{H_1}^x+(t-\alpha(x))A_{H_2}^x\bigr]B^y
\end{equation}
of constant mass $2t$.

\subsection{Positivity of the remaining terms}

It remains to check that the reference sum $\sum_s p_s A_s B_{s0}$ can supply all the products used above.
We first bound the total weight taken from each cell, distinguishing direct subtractions from those made through a cap.
We used at most $35\eta p_s$ directly at cell $s$.
At the caps we used at most $35\eta$ in the first application of Eq.~\eqref{eq:move} and $2\cdot3\cdot69\eta$ to reduce four caps to two.
The terms at $x_0$ require at most $207\eta$.
Taking the difference defining $\Delta$ at most doubles this bound, and the last step uses each coefficient twice.
The total coefficient at the caps is therefore at most $(35+6\cdot69+5\cdot207)\eta=1484\eta$.

We now convert these weights into a pointwise bound on Bob's side.
All the distributions subtracted there are bounded by $(13+6)\nu^y$, where the last $6\nu^y$ accounts for the redistribution onto $G_{H_1}\cap G_{H_2}$.
Expanding each $A_{H_j}$ with weights $p_s/P_j$ places the subtractions on cells with $G_s=G_{H_j}$.
Thus at cell $s$ we subtract from $p_s B_{s0}^y$ a measure supported on $G_s$ and bounded pointwise by
\begin{equation}
 19(35+6400\cdot1484)\eta\,p_s\nu^y
 \le 10^{-3}p_s\nu^y\qquad(\eta\le10^{-12}).
\end{equation}
By Eq.~\eqref{eq:domination}, Bob's remaining measure at each cell is nonnegative.
Its mass is independent of $y$ since each subtracted distribution is normalized and has a fixed coefficient.
Whenever this mass is positive, we use it as the weight of the product of $A_s$ and Bob's normalized remainder.
Together with the products obtained above, this gives a decomposition of Eq.~\eqref{eq:cell-law} with nonnegative weights independent of the settings.
The weights sum to one since the target distribution is normalized.
This proves Lemma~\ref{lem:sphere}.

\section{Uniformity over all local measurements}\label{app:concentration}

In this appendix, we prove the uniform concentration bound of Lemma~\ref{lem:uniform} for both families of random states.
Since the parties may choose their measurements after learning the state, we must control the largest deviation of $\mu_x$ from $\omega$ over all product measurements.
We will show that it suffices to control a finite family of matrices whose size grows subexponentially in Alice's joint dimension.

Let $q$ be the local dimension at each of Alice's $m$ sites and $D=q^m$ her joint dimension.
As in Section~\ref{sec:tree}, we arrange the coefficients of the state in a matrix $X$, with columns indexed by the basis vectors on Alice's side.
Each column is a vector on Bob's qubit, so $X$ has size $2\times D$ and $\|X\|_{\mathrm F}=1$.

For a Haar-random state of $m+1$ qubits, $q=2$ and $X$ is uniform on the real unit sphere in dimension $4D$.
For the states in Eq.~\eqref{eq:partners}, $q=2d$ and the underlying random vector $\ket Z$ is uniform on the real unit sphere in dimension $4d^m=2^{2-m}D$.
The map from $\ket Z$ to $X$ is a real-linear isometry since
\begin{equation}
 \|\ket{\Psi_Z}-\ket{\Psi_{Z'}}\|^2
 =\tfrac12\sum_{\mathbf i}
 \bigl(\|z_{\mathbf i}-z'_{\mathbf i}\|^2+
       \|J(z_{\mathbf i}-z'_{\mathbf i})\|^2\bigr)
 =\|\ket Z-\ket{Z'}\|^2 .
\end{equation}
In both cases the dimension of the underlying real vector space is proportional to $D$, with a constant that may depend on the fixed $m$ in Eq.~\eqref{eq:partners}.
Moreover, the law of $X$ is invariant under $\mathrm{SU}(2)$ acting on Bob's qubit, as discussed in Section~\ref{sec:uniform}.

To express the dependence of Bob's ensemble on the measurement, we associate a matrix $M_j$ with the POVM at each site $j$.
Write the nonzero rank-one effects at this site as $t_\ell\ket{\phi_\ell}\bra{\phi_\ell}$, with $\ket{\phi_\ell}$ normalized.
The rows of $M_j$ are $\sqrt{t_\ell}\bra{\phi_\ell}$.
Completeness gives $M_j^\dagger M_j=\id_q$ and hence $\sum_\ell t_\ell=q$.
For $M=\bigotimes_j M_j$, the unnormalized qubit vector associated with outcome $a$ is column $a$ of $XM^{\mathsf T}$.
The transpose appears because the rows of $M$ already contain the bra coefficients.

It suffices to test proximity to $\omega$ against a fixed finite list of real Lipschitz functions $f$ on $\mathbb S^2$, each with a prescribed positive tolerance.
Indeed, a weak neighborhood of $\omega$ contains one specified by finitely many continuous functions~\cite{Billingsley1999}, and these admit uniform approximations by Lipschitz functions on the sphere.
Subtracting the uniform mean from each $f$, we may assume $\int f\,\mathrm d\omega=0$.
The deviation $\int f\,\mathrm d\mu_x-\int f\,\mathrm d\omega$ then takes the form
\begin{equation}\label{eq:functional}
 F_f(M,X)=\sum_a\|w_a\|^2 f(\mathbf{u}(w_a)),\qquad
 w_a=(XM^{\mathsf T})_{\cdot,a},
\end{equation}
where $\mathbf{u}(w)$ denotes the Bloch vector of $w/\|w\|$.
A zero column contributes zero.

\subsection{Concentration for a fixed matrix}

We first establish concentration for a fixed matrix $M$.
To allow for the auxiliary matrices used in Section~\ref{app:rows}, we take $M$ to be any matrix with $D$ columns and bounded operator norm.
By the rotational invariance on Bob's side, each $w_a$ has an $\mathrm{SU}(2)$-invariant distribution.
Conditional on any nonzero norm, its Bloch direction is therefore uniform.
Since $f$ is centered, each summand of Eq.~\eqref{eq:functional} has mean zero, giving $\mathbb E_X F_f(M,X)=0$ without using $M^\dagger M=\id_D$.

To apply concentration on the sphere, we need a Lipschitz bound that is independent of the number of outcomes.
The direction of a column of small norm can change rapidly, but its weight in Eq.~\eqref{eq:functional} decreases quadratically with the norm.
More precisely, for any two columns $w,w'$ we have
\begin{equation}
 \big|\|w\|^2 f(\mathbf{u}(w))-\|w'\|^2 f(\mathbf{u}(w'))\big|
 \le C_f(\|w\|+\|w'\|)\|w-w'\|.
\end{equation}
To see this, we bound the contribution from the change in weight by $\|f\|_\infty(\|w\|+\|w'\|)\|w-w'\|$.
The change in $f$ is then multiplied by the smaller squared norm.
For nonzero vectors, the trace distance formula for pure qubit states~\cite{Watrous2018} gives
\begin{equation}
 \|\mathbf{u}(w)-\mathbf{u}(w')\|
 \le 2\left\|\frac{w}{\|w\|}-\frac{w'}{\|w'\|}\right\|
 \le\frac{4\|w-w'\|}{\min\{\|w\|,\|w'\|\}} .
\end{equation}
The smaller squared norm thus cancels the denominator, and the estimate follows from the Lipschitz continuity of $f$.
If either vector is zero, boundedness of $f$ suffices.

We will also need to approximate one measurement by another, so we allow both the state and the measurement matrix to vary.
Suppose $\|X\|_{\mathrm F}=\|X'\|_{\mathrm F}=1$ and $\|M\|_{\mathrm{op}},\|M'\|_{\mathrm{op}}\le K$.
Then $\|XM^{\mathsf T}\|_{\mathrm F}$ and $\|X'M'^{\mathsf T}\|_{\mathrm F}$ are at most $K$.
Summing and applying Cauchy--Schwarz gives
\begin{equation}\label{eq:Lipschitz}
 \begin{aligned}
 |F_f(M,X)-F_f(M',X')|
 &\le 2KC_f\|XM^{\mathsf T}-X'M'^{\mathsf T}\|_{\mathrm F}\\
 &\le 2KC_f\bigl(K\|X-X'\|_{\mathrm F}+\|M-M'\|_{\mathrm{op}}\bigr).
 \end{aligned}
\end{equation}
For fixed $M$, the Lipschitz constant in $X$ is thus at most $2K^2 C_f$.
Since the underlying sphere has dimension proportional to $D$, concentration on the sphere~\cite{Vershynin2018} gives, for every fixed $t>0$,
\begin{equation}\label{eq:concentration}
 \Pr\!\left(\left|F_f(M,X)\right|>t\right)
 \le 2\exp(-c_{f,K,t}D)
\end{equation}
with a positive constant independent of the number of rows.
In the case of Eq.~\eqref{eq:partners} this constant can also depend on the fixed number $m$.

\subsection{Bounding the supremum over measurements}\label{app:rows}

A local POVM can have arbitrarily many outcomes.
To use a finite net, we first bound the number of rows needed to control the supremum of $|F_f|$.

For qubits, it suffices to consider matrices $M_j$ with at most four rows~\cite{Dariano2005}.
Indeed, any collection of more than four qubit projectors is linearly dependent over the reals.
We vary the weights $t_\ell$ along such a dependence, keeping the vectors $\ket{\phi_\ell}$ fixed.
Since the sum of the weights stays constant, the interval on which they are all nonnegative is bounded.
Its endpoints give two POVMs with fewer nonzero effects whose mixture is the original POVM.
Since positive rescaling of a row preserves the corresponding Bloch directions, $F_f$ is linear in the weights at any one site.
We may therefore pass to an endpoint without decreasing $|F_f|$ and iterate at each site.
We can pad shorter matrices by zero rows.

For fixed $m\ge3$ and growing $q$, the analogous reduction to $q^2$ outcomes would leave $O(q^3)$ real parameters per site.
At $m=3$ this is already of order $D$.
We reduce the number of rows further by sampling in a way that preserves $F_f$ in expectation.

At each site we draw $N=\lceil C_m q\log(2q)\rceil$ labels independently, choosing $\ell$ with probability $t_\ell/q$ and using the row $\sqrt{q/N}\bra{\phi_\ell}$ for each draw.
We sample independently across sites and denote the resulting matrices by $S_j$ and their tensor product by $S$.
Then $\|S_j\|_{\mathrm F}^2=q$ and $\mathbb E S_j^\dagger S_j=\id_q$.
The expected total weight assigned to label $\ell$ is $N(t_\ell/q)(q/N)=t_\ell$.
By independence across sites and linearity in the weights at each site, we obtain, for every fixed $X$,
\begin{equation}
 \mathbb E_S F_f(S,X)=F_f(M,X).
\end{equation}
It remains to control the contribution of samples with large operator norm.
Each summand of $S_j^\dagger S_j$ has norm $q/N$.
The matrix Chernoff bound~\cite{Tropp2012} gives $\Pr(\|S_j\|_{\mathrm{op}}>\sqrt{2})\le q(e/4)^{N/q}$.
We take $C_m$ large enough that the probability of any failure is at most $q^{-2m}$.
Even on failure, $|F_f(S,X)|\le D\|f\|_\infty$ because $\|S\|_{\mathrm F}^2=D$.
Thus, uniformly in $X$ and the original measurements,
\begin{equation}
 \left|F_f(M,X)\right|
 \le \sup_{S}\left|F_f(S,X)\right|
     +O_f(q^{-m}),
\end{equation}
where we take the supremum over products of $N$-row matrices with Frobenius norm $\sqrt q$ and operator norm at most $\sqrt2$ at each site.
The sampled matrices need not satisfy $S_j^\dagger S_j=\id_q$.
This is why we established Eq.~\eqref{eq:concentration} for arbitrary matrices of bounded operator norm.

\subsection{Uniform concentration}

We now approximate the products by a finite net, changing one local matrix at a time.
This gives
\begin{equation}
 \left\|\bigotimes_{j=1}^m M_j-\bigotimes_{j=1}^m M'_j\right\|_{\mathrm{op}}
 \le B^{m-1}\sum_{j=1}^m\|M_j-M'_j\|_{\mathrm{op}}
\end{equation}
whenever all local operator norms are at most $B$.
Local nets of radius $\delta=\rho/(mB^{m-1})$ therefore give a net of radius $\rho$ in operator norm for the products.
We choose the centers in the sets being covered, so they obey the same norm bounds.
For admissible $r\times q$ matrices, the usual volume bound~\cite{Vershynin2018} gives at most $(1+2B/\delta)^{2rq}$ local centers.
Indeed, disjoint balls of radius $\delta/2$ about separated centers lie in a ball of radius $B+\delta/2$.

For qubits we take $r=4$ and $B=K=1$.
At fixed $\rho>0$ the logarithm of the number of product centers is $O(m\log(m/\rho))=o(2^m)$.
For fixed $m\ge3$ the auxiliary matrices have $r=N$, $B=\sqrt2$ and $K=2^{m/2}$.
The logarithm of the number of centers is then $O_{m,\rho}(q^2\log q)=o(q^m)$.
Thus for each fixed $\rho>0$ we need only $\exp(o(D))$ product centers in either case.

For each $f$, let $\epsilon$ be its tolerance.
For large $D$ the sampling error is at most $\epsilon/3$, and by Eq.~\eqref{eq:Lipschitz} we can choose a fixed $\rho$ so that the net introduces an error of at most $\epsilon/3$.
Any deviation exceeding $\epsilon$ therefore implies a deviation exceeding $\epsilon/3$ at some center.
Since the centers are independent of the state, Eq.~\eqref{eq:concentration} and a union bound over all centers and test functions give a failure probability at most $\exp(-cD)$ for some $c>0$ and all sufficiently large $D$.
This proves Lemma~\ref{lem:uniform}.

\end{document}